\documentclass[12pt]{article}

\usepackage[utf8]{inputenc}
\usepackage[english]{babel}
\usepackage[a4paper, top=2cm, bottom=2cm, left=3cm, right=3cm, marginparwidth=1.75cm]{geometry}

\usepackage{amsmath, amsthm, amssymb, amsfonts, latexsym, amscd}
\usepackage{booktabs}
\usepackage{graphicx}
\usepackage[all]{xy}

\usepackage{authblk}

\usepackage{xcolor}
\definecolor{linkgreen}{rgb}{0,0.45,0}
\usepackage[colorlinks=true, allcolors=linkgreen]{hyperref}

\newtheorem{theorem}{Theorem}[section]
\newtheorem{lem}[theorem]{Lemma}
\newtheorem{proposition}[theorem]{Proposition}

\theoremstyle{definition}
\newtheorem{definition}[theorem]{Definition}
\newtheorem{example}[theorem]{Example}

\newtheorem{remark}[theorem]{Remark}
\newtheorem{cor}[theorem]{Corollary}

\newcommand{\gr}{\mathrm{gr}}
\newcommand{\rank}{\mathrm{rank}}

\newcommand{\GG}{\mathcal{G}}
\newcommand{\FF}{\mathcal{F}}
\newcommand{\PP}{\mathcal{P}}
\newcommand{\QQ}{\mathcal{Q}}
\newcommand{\MM}{\mathcal{M}}
\newcommand{\NN}{\mathcal{N}}
\renewcommand{\hom}{\mathrm{Hom}}
\newcommand{\tor}{\mathrm{tors}}
\newcommand{\coker}{\mathrm{coker}}
\newcommand{\ext}{\mathrm{Ext}}

\newcommand{\bl}[1]{{\color{blue}#1}}

\title{Physical Solutions and Degrees of Freedom of Linear Gauge Systems}

\author[1]{Simon Lyakhovich\thanks{Email: \texttt{sll@phys.tsu.ru}}}
\author[2]{Dmitri Piontkovski\thanks{Email: \texttt{dpiontkovski@hse.ru}}}
\author[1]{Alexey Sharapov\thanks{Email: \texttt{sharapov@phys.tsu.ru}}}

\affil[1]{Department of Quantum Field Theory, Tomsk State University, Lenin Ave. 36, Tomsk 634050, Russia}
\affil[2]{Department of Mathematics for Economics, HSE University, Myasnitskaya Str. 20, Moscow 101990, Russia}

\date{} 

\begin{document}
\maketitle

\begin{abstract}
We address the problem of manifestly covariant counting of physical degrees of freedom for general, not necessarily Lagrangian, linear systems of partial differential equations with constant coefficients. Using commutative and homological algebra, we associate a solution module with the matrix symbol of the system and define the module of physical solutions as its torsion submodule. The dimension of the Cauchy surface and the number of physical degrees of freedom are identified with the Krull dimension and the multiplicity of this torsion module, respectively. Within this framework, we propose two  algorithms for computing the number of physical degrees of freedom: one based on minor determinants of the matrix symbol
---which, in particular, implies that a system and its formal adjoint share the same number of physical degrees of freedom---and another relying on Hilbert series of graded  modules. The latter approach establishes a direct connection with Einstein's classical notion of the strength of differential equations. Finally, we highlight parallels between gauge field theory and mathematical control theory.
\end{abstract}

\section{Introduction}
Gauge systems are diverse and ubiquitous. Based on the principle of gauge invariance, they underlie all known physical models of fundamental interactions, ranging from General Relativity and the Standard Model to string theory. A common feature of all gauge theories is the presence of unphysical degrees of freedom---dynamical variables whose time evolution is left undetermined by the equations of motion. Although unobservable, these variables play a crucial role, maintaining the manifest invariance of the field equations under fundamental physical symmetries and governing the structure of consistent interactions. This feature gives rise to a specific mathematical problem, namely, determining the number of physical degrees of freedom for a given system of partial differential equations (PDEs).

For Lagrangian systems, this problem is traditionally addressed via the Dirac--Bergmann algorithm for constrained Hamiltonian systems~\cite{Dirac, HT}. While powerful, this approach has notable limitations: by relying on an explicit choice of time, it breaks manifest spacetime covariance, which often results in cumbersome calculations. Moreover, it cannot be applied to equations that do not follow from the principle of least action.

Apparently, the first covariant approach to counting the physical degrees of freedom for general field equations was proposed by Einstein in his final scientific work~\cite{Einstein1956}. There, Einstein introduced the notion of the \emph{strength} of a PDE system  as a measure of its solution space. The basic idea was to evaluate the dimension of the solution space by studying the asymptotic growth of the number of free Taylor series coefficients in the general solution modulo gauge equivalence. This approach has been further developed and applied to various models by many authors; see, e.g.,~\cite{  Mariwalla1974, Schutz1975, Matthews1987, Sue1991, Seiler1994, GR}. In particular, a relation was established between Einsteinian strength and the Cartan characters of exterior differential systems~\cite{ Sue1991, Seiler}.

Another manifestly covariant method for counting  physical degrees of freedom was proposed in~\cite{KLS1}. The key ingredients of this method are the differential orders of the equations, the generators of gauge symmetries and Noether identities, as well as the differential orders of higher reducibility relations, if present. For irreducible gauge symmetries and Noether identities, the method has been shown to agree with Einstein's approach and can be derived from it. In the same paper \cite{KLS1}, it was conjectured that the equivalence between the two approaches also holds in the general case of theories with reducible gauge symmetries and identities.  In this paper, we provide a rigorous proof of this conjecture for general linear systems of PDEs with constant coefficients.
We also introduce the module of physical solutions as a certain torsion module over a polynomial ring, whose multiplicity coincides with the number of physical degrees of freedom. Based on this construction, we propose a new algorithm  for computing the {number of} physical degrees of freedom in terms of 
 minor determinans of the matrix 
 of the PDE system. The algorithm consists of the following steps.

 1. Write out the symbol matrix of the system; its entries are differential operators, that is, polynomials in $\partial = (\partial_0, \dots, \partial_{d-1})$. 

 2. Calculate its rank, say, $r$.
 
 3. Find all $r\times r$ minor determinants of this matrix; they are polynomials in $\partial$.  

4. Find the greatest common divisor $\Delta_r$ of these polynomials.

5. Its degree $\deg \Delta_r$ is equal to the number of physical degrees of freedom $N_{\mathrm{phys}}$.

It turns out that gauge systems have also been extensively studied  in mathematical control theory, specifically in the context of distributed parameter systems governed by PDEs (see, e.g., \cite{Oberst1990, Zerz2000, Zerz2003, Fabia, Robertz2015} and references therein). Remarkably, the control-theoretic framework has developed largely independently of gauge field theory, establishing its own terminology.  For instance, what is referred to as the {\em physical sector} in field theory is known as the {\em autonomous sector} in control theory, whereas {\em gauge freedom} corresponds to  {\em controllability}. 
While control theory is primarily concerned with completely controllable systems---which, from the gauge-theoretic perspective, means that all solutions are pure gauge---field theorists are mainly interested in the properties of the autonomous sector accommodating the physical degrees of freedom.
Table   \ref{tab:dictionary}  below  provides a brief dictionary translating equivalent notions between the two languages. 

\begin{table}[ht]
\centering
\caption{Dictionary between gauge systems and control systems.}
\label{tab:dictionary}
\begin{tabular}{ll}
\toprule
\textbf{Gauge Systems} & \textbf{Control Theory} \\
\midrule
Field equations & System equations \\
Physical sector & Autonomous sector \\
Gauge freedom & Controllability \\
Gauge symmetry generators \qquad \qquad& Parametrization operators \\
Gauge parameters & Free inputs / driving variables \\
Noether identities & Compatibility conditions \\
{Topological field theory} & Completely controllable system \\
\bottomrule
\end{tabular}
\end{table}

Notably, despite this independent development, both disciplines have come to rely on the same mathematical machinery. For PDEs with constant coefficients, this machinery is provided, besides the standard analytical tools,  by commutative and homological algebra.
One of the aims of the present paper is to draw the attention of specialists in both fields to this parallelism and to help bridge the gap between the two communities. 

To make this paper accessible to mathematical physicists working in gauge field theory, we supplement the abstract homological constructions with brief explanations and physical motivations, even though many of these structures are standard in commutative algebra and partial differential equations. Proofs of the main theorems and auxiliary results are relegated to Appendices A–D. Readers primarily interested in applications rather than formal proofs may skip directly to the expressions (\ref{edeg}) and (\ref{N1}) for the physical degrees of freedom and the illustrative examples. 

The rest of the paper is organized as follows. In Section~\ref{PDEE}, we set up our notation for linear PDE systems  and recall the notions of gauge symmetries, Noether identities, and compatibility operators. Section~\ref{MPS} is devoted to the module-theoretic approach to systems of linear PDEs with constant coefficients. Here, we pass to symbols of differential operators and informally review some standard constructions from commutative algebra.
Using this algebraic framework, we introduce the solution module of a linear PDE system and briefly discuss its Hilbert resolution and the associated Malgrange isomorphism.
In Section~\ref{S4}, we turn to gauge systems. We identify gauge freedom with the free part of the solution module and define the module of physical solutions as its torsion submodule. 
Building on these definitions, in Section~\ref{Gfix} we give an algebraic reinterpretation of the gauge-fixing procedure used in physics. 
In Section~\ref{S6}, we relate the dimension of the Cauchy surface and the number of physical Cauchy data to the Krull dimension and the multiplicity of the module of physical solutions, respectively. The next two sections contain the main results of the paper. Specifically, in Section~\ref{S7}, we present a new formula for the number of physical degrees of freedom in terms of 
minor determinants of the matrix defining the PDE system. 
In particular, we show that any PDE system and its formal adjoint possess the same number of physical degrees of freedom. In Section~\ref{S8}, we develop an alternative approach to counting them. This approach is based on the machinery of Hilbert series for graded modules and requires first bringing the initial system of PDEs into a strongly integrable form.
Although this method is technically more involved than the previous one, the resulting formula for the physical degrees of freedom admits a direct physical interpretation in terms of the equations of motion, gauge symmetry generators, and Noether identities. Finally, we show that our approach gives the same value of the physical degree of freedom   
as the one based on Einstein's asymptotic formula. 
It also provides a new perspective on the role of St\"uckelberg fields, as discussed in Appendix D.

\section{Partial differential operators and equations}\label{PDEE}

Let $\Omega$ be an open domain in $\mathbb{R}^d$ equipped with the Cartesian coordinates $x^1, \ldots, x^d$, and let $\mathcal{D}=\mathbb{C}[\partial_1,\ldots,\partial_d]$ denote the commutative ring of differential operators with constant coefficients. Henceforth, we use the shorthand notation $\partial_\mu=\partial/\partial x^\mu$  for the partial derivative operators. By a matrix differential operator $\hat A$ of type $m\times n$ on $\Omega$, we mean the operator defined by the relation  
\begin{equation}\label{A}
(\hat A f)_i = \sum_{j=1}^n A_{i j}(\partial) f_j\,, \qquad i = 1, \ldots, m\,,
\end{equation}
where $f_j \in C^\infty(\Omega, \mathbb{C})$ and $A_{ij}(\partial)\in \mathcal{D}$. The set of all such operators forms a $\mathcal{D}$-module, denoted by $\mathcal{D}^{m\times n}$. If $\hat B$ is another operator of type $l\times m$, the composition  $\hat B\hat A\in \mathcal{D}^{l\times n}$ is defined  via standard matrix multiplication. 

Each operator \eqref{A} gives rise to a system of linear PDEs:
\begin{equation}\label{Af}
\hat Af = 0\,.
\end{equation}
A central problem in the theory of linear PDEs is to characterize all solutions $f=(f_1,\ldots, f_n)^T$ to (\ref{Af}) whose components belong to a suitable function space $\FF\subset C^\infty(\Omega, \mathbb{C})$ stable under differentiation and to investigate the structure of the linear space spanned by these solutions. In the present paper, we focus primarily on the algebraic and homological aspects of this problem. 

The operator $\hat{A}$ and the system \eqref{Af} are called \emph{overdetermined} (resp., \emph{underdetermined}) if there exists a nonzero differential operator $\hat L \in \mathcal{D}^{k\times m}$ (resp., $\hat R \in \mathcal{D}^{n\times l}$) such that $\hat L \hat A = 0$ (resp., $\hat A \hat R = 0$).\footnote{Notice that according to this definition, a system may be both overdetermined and underdetermined simultaneously.} In the physics literature, underdetermined systems are usually called \emph{gauge-invariant}. This terminology reflects the fact that the underdetermined system \eqref{Af} admits solutions of the form $f = \hat R g$ for all $g \in \FF^l$. These solutions, for various choices of $\hat R$, span a linear space and are considered trivial. The space of ``physical solutions'' is then identified with the equivalence classes of all solutions modulo trivial ones.

Associated with \eqref{Af} is the system of inhomogeneous equations
\begin{equation}\label{Afh}
\hat Af = h\,,
\end{equation}
for some $h \in \FF^m$, which is called the \emph{source}. In contrast to \eqref{Af}, this system may  not possess any solutions.
Indeed, if the operator is overdetermined, applying $\hat L$ to both sides of \eqref{Afh} yields the necessary solvability condition   $\hat L h = 0$. This leads to the problem of determining a full set of solvability conditions and motivates the following definition.

\begin{definition}
A differential operator $\hat A_{-1} \in \mathcal{D}^{k\times m}$ is called a \emph{compatibility operator} for $\hat A$ if $\hat A_{-1} \hat A = 0$ and, for any other operator $\hat A'_{-1} \in \mathcal{D}^{l\times m}$ satisfying $\hat A'_{-1} \hat A = 0$, there exists a differential operator $\hat B \in \mathcal{D}^{l\times k}$ such that $\hat A'_{-1} = \hat B \hat A_{-1}$.
\end{definition}

According to this definition, the linear equation $\hat A_{-1} h = 0$ provides a necessary condition for the inhomogeneous system \eqref{Afh} to possess a solution. If the source $h$ obeys this condition, the inhomogeneous system is called \emph{compatible}. Applying the operator $\hat A_{-1}$ to a compatible system (\ref{Afh}) yields differential identities among the individual equations constituting the system. In the physics literature, these identities are known as the \emph{Noether identities}.

\begin{example}\label{Ex1}
To illustrate these concepts, consider the relativistic wave equations for the electromagnetic field in $d$-dimensional Minkowski space. In terms of the vector potential $A_\mu(x)$, the field equations read\footnote{Hereafter, we use Einstein's summation convention over repeated indices.}
\begin{equation}\label{EM_eq}
\square A_\mu - \partial_\mu\partial^\nu A_\nu = J_\mu\,,
\end{equation}
where $\square= \partial^\nu\partial_\nu $ is the d'Alembert operator,  $J_\mu$ is the electric current, and all indices are raised  and lowered   with the Minkowski metric $\eta_{\mu\nu}$. This system provides an example of a matrix differential operator of type $d\times d$. Taking the divergence of both sides of \eqref{EM_eq} yields the compatibility condition $\partial^\mu J_\mu = 0$, which implies that the field equations can admit a solution only if the electric current $J_\mu$ is conserved. Hence, the wave operator defining the left-hand side of \eqref{EM_eq} is overdetermined. Being formally self-adjoint, it is simultaneously underdetermined. Indeed, any vector potential of the form $A_\mu = \partial_\mu \varphi$ clearly satisfies the source-free equations ($J_\mu = 0$) for an arbitrary scalar function $\varphi$. Such configurations are  called \emph{pure gauge}. Accordingly, two solutions $A_\mu$ and $A_\mu'$ are said to be gauge-equivalent if their difference $A'_\mu - A_\mu$ is a pure gauge.
\end{example}

\section{The module of physical solutions}\label{MPS}

\subsection{Symbols of operators}
By virtue of Eq.  (\ref{A}), each system of linear PDEs is completely determined by a matrix differential operator $\hat A=(A_{ij}(\partial))$. Replacing the partial derivatives $\partial_\mu$ with the algebraic indeterminates $p_\mu$, we obtain an $m\times n$ matrix 
$A=(A_{ij}(p))$ with polynomial entries. The matrix $A$ is called the {\em symbol} of the differential operator $\hat{A}$. Clearly, there is a one-to-one correspondence between the operators  and their symbols. Hereafter, we denote the ring of  complex polynomials $\mathbb{C}[p_1,\ldots, p_d]$   by $\PP$ and use the notation $\PP^{m\times n}$ for the space of $m\times n$ matrices over $\PP$.

In applications, one encounters symbols when solving linear PDEs via the Fourier method. Applying the Fourier transform $F$ on $\mathbb{R}^d$ to the inhomogeneous system (\ref{Afh})  yields a system of linear {\em algebraic} equations for $F(f)$ whose coefficient matrix $A=F(\hat A)$ coincides {(up to the substitution $p_\mu\to \mathrm{i}p_\mu$)} with the symbol of the differential operator $\hat A$. From this perspective, the abstract indeterminates $p_\mu$  acquire the meaning of momenta canonically conjugate to the position coordinates $x^\mu$. 

The notion of a symbol is also useful for  studying compatibility conditions and gauge invariance. A system with symbol $A\in \PP^{m\times n}$ is overdetermined if and only if there exists a nonzero row vector $u\in \PP^{1\times m}$ satisfying the linear equation  $uA=0$. Similarly,  the system is underdetermined if and only if there exists a nonzero column vector $v\in \PP^{n\times1}$ such that $Av=0$. These two problems are inherently dual.  Applying matrix transposition yields the relation $A^T u^T=0$ for the row vector and $v^TA^T=0$ for the column vector. Hence, a system with symbol $A$ is overdetermined (resp., underdetermined) whenever its transpose $A^T$ is underdetermined (resp., overdetermined), and vice versa. 
Thus, we are led to study solutions of systems of linear equations over the polynomial ring $\PP$. 

In terms of modern algebra,  one can think of the symbol $A$ as a matrix defining a homomorphism $A:\PP^n\to\PP^m$ of free $\PP$-modules of ranks $n$ and $m$, respectively.\footnote{By abuse of notation, we denote the homomorphism and its matrix by the same symbol.} The kernel of this homomorphism $\ker A\subset \PP^n$ completely characterizes the solutions to our linear problem $Av=0$. The principal difficulty here is that the {module} $\ker A$ is not generally free and  cannot be described in terms of a basis of linearly independent solutions. This limitation necessitates a more subtle notion of a ``{general solution}'', rooted in homological algebra.

\subsection{Rank, torsion, localization and dualization}

When studying  modules over  polynomial rings, it is often useful to extend the ring $\PP$ to its field of fractions $\QQ=\mathbb{C}(p_1,\ldots,p_d)$, whose elements are rational functions of the variables $p_\mu$. The tensor product $\QQ\otimes_\PP \MM$ then becomes a vector space over $\QQ$, where $q(1\otimes_\PP m)=q\otimes_\PP m$ for all $q\in \QQ$ and $m\in \MM$. This process, called {\em localization}, allows one to  pass seamlessly from  the category of modules to the much simpler category of vector spaces. In particular, applying the localization functor\footnote{Functoriality means that any module homomorphism $f:\MM\to \NN$ naturally induces a linear map
$f_\QQ: \QQ \otimes_\PP \MM \to \QQ \otimes_\PP \NN$ defined by ${f}_\QQ(q\otimes_\PP m)=q\otimes_\PP f(m)$.}
$\QQ\otimes_\PP-$ to the free module $\PP^n$ yields the $n$-dimensional vector space $\QQ^n= \QQ\otimes_\PP   \PP^n$. Consequently, the rank of the free module $\PP^n$  equals the dimension of its localization $\QQ^n$.
 More generally, the rank of an arbitrary $\PP$-module $\MM$ is defined as
\begin{equation*}
    \rank\, \MM=\dim_{\QQ}(\QQ\otimes_\PP \MM)\,.
\end{equation*}
This provides an important numerical invariant of  a $\PP$-module. To simplify our notation, the localized module $\QQ\otimes_\PP \MM$  will henceforth be denoted simply by $\MM_\QQ$.

Another invariant of a module $\MM$, which will be crucial in our subsequent considerations, is the {\em torsion submodule} $\tor (\MM)\subset \MM$. This consists of those elements of $\MM$ which are annihilated by nonzero elements of the ring $\PP$. Here is the formal definition:
\begin{equation*}
    \tor(\MM)=\big\{m\in \MM\; \big |\; \exists r\in \PP \setminus \{0\}\;\;\text{such that}\;\; rm=0 \big\}\,.
\end{equation*}
The elements of $\tor(\MM)$ are called {\em torsion elements} of $\MM$; accordingly, a module  satisfying $\MM=\tor(\MM)$ is called a {\em torsion module}. It is clear from the definition that $\tor(\PP^n)=0$  and $\rank\,\MM=0$ if and only if $\MM$ is a torsion $\PP$-module.  Thus, one can use these invariants--- $\rank$ and $\tor$---to gauge the freeness of a given $\PP$-module $\MM$. 

Besides localization, we will extensively use yet another functor $(-)^\ast=\hom_\PP(-, \PP)$, called {\em dualization}. By definition, the dual $\PP$-module
$\MM^\ast=\hom_\PP(\MM, \PP)$ consists of all homomorphisms $\varphi:\MM\to \PP$ to the free rank-one module $\PP$. Again, dualization of modules extends naturally to their homomorphisms: for any homomorphism $f: \MM\to \NN$, one defines the homomorphism  $f^\ast: \NN^\ast \to\MM^\ast$ of dual modules
by the rule $f^\ast(\varphi)=\varphi \circ f$ for all $\varphi\in \hom_\PP(\NN,\PP)$. Notice that, contrary to the localization functor, the dualization functor reverses the direction of homomorphisms (i.e., it is contravariant).  It follows from the definition that $(\PP^n)^\ast\simeq \PP^n$, analogously to finite-dimensional vector spaces. On the other hand, $\MM^\ast=0$ for any torsion $\PP$-module $\MM$.\footnote{By assumption, each $m\in \MM$ is annihilated by
some nonzero $r\in \PP$, so that $\varphi(rm)=r\varphi(m)=0$   for all $\varphi\in \MM^\ast$. Since the polynomial ring $\PP$ has no zero divisors, the last equality implies that $\varphi(m)=0$ for all $m\in \MM$; and hence, $\varphi=0$. }

The following easily verified isomorphism, valid for finitely generated $\MM$,
\begin{equation*}
    \hom_\QQ(\QQ\otimes_{\PP}\MM, \QQ)\simeq\QQ\otimes_\PP \hom_\PP(\MM, \PP)
\end{equation*}
implies that localization commutes with dualization. This renders the notation $\MM_\QQ^\ast$ unambiguous. The other important properties of the dualization and localization functors are formulated in terms of their induced action on homomorphisms. 

Recall that a sequence of $\PP$-module homomorphisms 
\begin{equation}\label{C}
   \mathcal{C}: \xymatrix{ \cdots \ar[r] & \MM^{i-1} \ar[r]^{h^i}& \MM^{i}\ar[r]^{h^{i+1}}& \MM^{i+1}\ar[r] &\cdots}
\end{equation}
is called {\em exact} if $ \mathrm{im}\,h^{i}=  \ker h^{i+1}$.  Applying the localization functor to this sequence yields a new sequence of $\QQ$-vector spaces:
\begin{equation}\label{CQ}
   \mathcal{C}_\QQ: \xymatrix{ \cdots \ar[r] &  \MM^{i-1}_\QQ \ar[r]^{h^i_\QQ}&   \MM^{i}_\QQ\ar[r]^{h^{i+1}_\QQ}&  \MM^{i+1}_\QQ\ar[r] &\cdots}
\end{equation}
It is a standard fact of homological algebra that the new sequence $\mathcal{C}_\QQ$ remains exact. For this reason, one refers to localization as an {\em exact functor}. Contrary to this, the dualization functor is not exact. Dualizing the exact sequence (\ref{C}) yields a new sequence of homomorphisms 
\begin{equation}\label{C_star}  
\mathcal{C}^\ast: \xymatrix{ \cdots \ar[r] & \MM_{i+1} \ar[r]^{{h_{i+1}}}& \MM_{i}\ar[r]^{{h_{i}}}& \MM_{i-1}\ar[r] &\cdots} \,,
\end{equation}
where we denoted $\MM_i=(\MM^i)^\ast$ and $h_i=(h^i)^\ast$. One can see that $\mathrm{im}\, h_{i+1}  \subset \ker h_{i} $, but this inclusion may well be proper.  The defect of exactness is thus measured by the quotients  $H_i(\mathcal{C}^\ast)=\ker h_{i}/\mathrm{im}\,h_{i+1}$, called the {\it cohomology modules}.  

\subsection{Hilbert resolution and Malgrange isomorphism}
Coming back to the problem of finding a general solution to the linear system $Av=0$ over polynomials, we interpret the matrix $A$ as the matrix of a homomorphism $A: \PP^n\to \PP^m$. Associated with this homomorphism are two submodules: $\ker A\subset \PP^n$ and $\mathrm{im}\,A\subset \PP^m$. The former consists of the solutions to our linear system, while the latter defines the quotient module $\coker A=\PP^m/\mathrm{im}\,A$. In general, neither the module $\ker A$  nor $\mathrm{coker}\, A$ is free. However, the famous {\em Hilbert's syzygy theorem} ensures the existence of a finite exact sequence of $\PP$-modules:
\begin{equation}\label{ResA}
    \xymatrix{ 0\ar[r]&
     \PP^{m_{N}}\ar[r]^{A_{N-1}}&\cdots \ar[r]&\PP^{m_2}\ar[r]^{A_1}& \PP^{m_1}\ar[r]^-{A_0}&\PP^{m_0}\ar[r]^-\pi&\mathrm{coker}\, A\ar[r]&0\,,
    }
\end{equation}
where $N\leq d$. The matrix $A_0$ defines a {\em finite presentation} of the module $\coker A$, and $\mathrm{im}\,A=\ker \pi$ is called the {\em first syzygy} module of the presentation.  In particular, one can  take $m_0=m$, $m_1=n$, and $A_0=A$. Then the exactness of the sequence (\ref{ResA}) implies that any solution to the equation $Av=0$ has the form $v=A_1u$ for some $u\in \PP^{m_2}$. In other words, the columns of the matrix $A_1$ generate the module $\ker A$.  The generators, however, are not free, and relations among them are controlled by the {\em second syzygy} module $ \mathrm{im}\,A_2= \ker A_1 \subset \PP^{m_2}$, and so on.  Thus, the sequence of matrices $(A_1,A_2,\ldots, A_{N-1})$ may be thought of as parametrizing the general solution to the linear system $Av=0$. The number $N$ is called the length of the resolution. Neither the resolution (\ref{ResA}) nor its length is uniquely determined by the matrix $A$. Only the minimum length of a free resolution has an invariant meaning.  This minimum value is called the {\em projective dimension} of the module $\coker\, A$. The projective dimension measures how far a $\PP$-module  is from being free.

Recall that a $\PP$-module $\FF$ is called {\it injective} if the  contravariant functor $\hom_\PP(-, \FF)$ turns any exact {sequence} into an exact sequence (with reversed arrows).\footnote{ A typical example of an injective $\PP$-module is provided by the space of formal power series $\mathbb{C}[[x_1,\ldots, x_d]]\simeq \hom_{\mathbb{C}}(\PP,\mathbb{C})$, where the generators of the polynomial ring $\PP$ act as partial derivatives, $p_\mu f={\partial f}/{\partial x^\mu}$.  } Applying such a functor to the exact sequence (\ref{ResA}) with $A_0=A$ and using the obvious isomorphism $\hom_\PP(\PP^n,\FF)\simeq\FF^n$, one obtains the exact sequence
\begin{equation}\label{RAF}
    \xymatrix{ 
    0 \ar[r] & \hom_\PP(\coker A, \FF) \ar[r]^-{\pi^\ast} & \FF^{m_0} \ar[r]^-{A_0^T} & \FF^{m_1} \ar[r]^-{A^T_1} & \cdots \ar[r]^-{{A^T_{N-1}}} & \FF^{m_N} \ar[r] & 0\,,
    }
\end{equation}
where $A^T$ is the matrix transposed to $A$. In particular,
\begin{equation}\label{Mal}
    \ker_\FF A^T\simeq \hom_\PP(\coker\, A, \FF)\,.
    \end{equation}
This isomorphism is due to Malgrange \cite{Malgr, AN}. It establishes a relation between the solutions to the linear system $A^T u=0$ for  $u\in \FF^n$ and the module $\coker\, A$. 

An injective $\PP$-module $\FF$ is called an {\it injective cogenerator} if $\hom_\PP(\MM, \FF)\neq 0$ for any nontrivial $\PP$-module $\MM$. An important example of an injective cogenerator is provided by the space of smooth {complex-valued} functions $C^\infty(\Omega)$ on an open {\em convex} domain $\Omega\subset \mathbb{R}^d$, where the generators of $\PP$ act by differentiation, $p_\mu f={\partial f}/{\partial x^\mu}$. It follows directly from the definition that if $\coker\, A\neq 0$, the equation  {$\hat A^T u=0$} is guaranteed to possess a nonzero solution  $u\in \FF^m$. 
This ensures the existence of a nontrivial smooth solution for any system of linear PDEs  on a convex domain $\Omega$   with symbol $A^T$ such that $\coker\, A\neq 0$. By swapping the roles of $A$ and $A^{T}$, it follows that the solutions to the original system $\hat A f = 0$ are dually controlled by the module $\coker\, A^T$. For this reason, we will refer to $\coker A^T$ as the {\em solution module} for the system $\hat A f=0$. 

\section{Physical solutions} \label{S4}

As explained in the previous section, the module $\coker A^T$ carries the full information about solutions to the equation $\hat A f=0$ via the Malgrange isomorphism (\ref{Mal}). From a physical perspective, however, not all solutions are of equal interest. For underdetermined systems, the field equations admit trivial (or {\em pure gauge}) solutions $f = \hat A_1 g$, where the operator $\hat{A}_{1}$ arises from the Hilbert resolution \eqref{ResA} of $\coker\, A$.\footnote{In the physics literature, the columns of the matrix differential operator $\hat A_1$ are called {\em gauge symmetry generators} \cite{HT}.} Consequently, two solutions $ f_1, f_2 \in \FF^n$ are considered  {gauge-equivalent} if their difference $f_2 - f_1 = \hat A_1 g$ is a pure gauge solution. Following standard physics terminology, we refer to  these equivalence classes $[f]$ as  {\em physical solutions}.  
Our immediate goal is to characterize and analyze these equivalence classes in module theoretic terms.  

\begin{example} To illustrate the difference between general and physical solutions, let us consider the de Rham complex of an open convex domain $\Omega\subset \mathbb{R}^d$:
\begin{equation}\label{Re}
    \xymatrix{ 0\ar[r]&
     \Lambda^0(\Omega)\ar[r]^{\mathrm{d}}&\Lambda^1(\Omega)\ar[r]^-{\mathrm d}& \cdots\ar[r]^{\mathrm d}&\Lambda^{d-1}(\Omega)\ar[r]^-{\mathrm d} &\Lambda^d(\Omega)\ar[r]&0\,.
    }
\end{equation}
The closedness condition for a $p$-form $\omega\in \Lambda^p(\Omega)$ defines  a linear system of PDEs, $\mathrm{d}\omega=0$. Truncating the de Rham complex at degree $p$ and dropping the terms to the left, we obtain the compatibility complex for the differential operator $\mathrm{d}:\Lambda^p(\Omega)\to\Lambda^{p+1}(\Omega)$. Since the domain $\Omega$ is convex, the de Rham complex is acyclic in positive degrees, which implies that every closed form is exact. As a result,  all solutions are of  the pure gauge form $\omega =d\lambda$ for some $\lambda \in \Lambda^{p-1}(\Omega)$ whenever $p>0$; this means the absence of physical solutions. For $p=0$, the space of physical solutions is naturally isomorphic to the zeroth cohomology group, $H^0(\Omega)\simeq\mathbb{R}$. 

\end{example}

 Since the space of trivial solutions is entirely controlled by the submodule $\mathrm{im}\,A_1=\ker A$, it is natural to  refer to $\ker A$ as the {\em module of pure gauge solutions}. Accordingly,  we say that a system of PDEs has no gauge freedom if $\ker A=0$. Let us start with the following simple observation. 
 
\begin{proposition}\label{P41}
    For a system without gauge freedom  $(\ker A=0)$, the solution module consists of torsion elements, i.e.,
    $$
    \coker\, A^T=\tor(\coker\, A^T)\,.
    $$
\end{proposition}
\begin{proof}
    Since $\ker A=0$, the symbol matrix $A$ has maximal rank $n$. Let $M$ be {an $n\times n$ submatrix of the transpose matrix $A^T$ with $\det M\neq 0$}. Without loss of generality, we may assume that the matrix $A^T$ has the block form $A^T=(M| N)$ for some $n\times (m-n)$ matrix $N$. Using the adjugate matrix of $M$, define the homomorphism $B:\PP^n\to \PP^m$ by the block matrix $B=\binom{M^{\mathrm{adj}}}{0}$. It follows from the identity
    $$
    A^TB=(\det M)\cdot 1_{n\times n}
    $$
    that for any $u\in \PP^n$ the element $(\det M)u\in \mathrm{im}\,A^T$. Hence, the residue class of $(\det M)u$ in $\coker\, A^T$ vanishes. Since $\det M \neq 0$, this ensures that the residue class of $u$ is a torsion element, i.e., $u+\mathrm{im} A^T\in \tor(\coker\, A^T)$. In dual terms, this implies that all components of a solution to the differential equation $\hat Af=0$ are annihilated by the scalar operator \(\widehat{\det M}\), that is, $\widehat{\det M} f_a=0$.
\end{proof}
\begin{remark}\label{R1}
    Recall that  the {\em annihilator} of a $\PP$-module $\MM$ is an ideal of $\PP$ defined as
    $$
    \mathrm{Ann}_{\PP}(\MM)=\big\{ r\in \PP\;\big|
    \; rm=0\,,\quad \forall m\in \MM\,\big\}\,.
    $$
    The proof of the above proposition implies that $   \mathrm{Ann}_{\PP}(\coker\, A^T) $ contains the ideal generated by all $n\times n$ minors of the matrix $A$. The latter is known as the zeroth Fitting ideal of  the solution module, denoted by $\mathrm{Fitt}_0(\coker\, A^T)$. Although in general these ideals are different, they share the same radical\footnote{Recall that $a\in \sqrt{I}$ if and only if $a^n\in I$ for some $n\in \mathbb{N}.$}: $$\sqrt{\mathrm{Ann}_\PP(\coker\,A^T)}=\sqrt{\mathrm{Fitt}_0(\coker A^T)}\,,$$ see \cite[Prop. 20.7]{Eisenbud}.   
\end{remark}

Intuitively, one can think of gauge freedom as the presence of a free submodule in the solution module $\coker\, A^T$, which in the dual picture  corresponds to free functional parameters in the general solution to a differential equation. The next proposition supports this intuition. 

\begin{proposition}\label{P44}
    $$
    \rank(\coker\, A^T)=\rank(\ker A)\,.
    $$
\end{proposition}
\begin{proof}
    Applying the localization functor to the exact sequence 
    $$
  \xymatrix{  \PP^m\ar[r]^-{A^T}&\PP^n\ar[r]&\coker\,A^T\ar[r]& 0}
    $$
    yields the exact sequence of $\QQ$-vector spaces:
    $$
   \xymatrix{{\QQ^m}\ar[r]^-{A^T}&\QQ^n\ar[r]&\QQ^n/(\mathrm{im}\,A^T)_\QQ\ar[r]& 0}\,.
    $$
    By the formula for the dimension of the quotient vector space, we obtain
    $$
    \rank(\coker\, A^T)=n-\rank(\mathrm{im}\,A^T)=n-\rank (A^T)\,.
    $$
    Since $\rank\, A^T=\rank\, A$, we can continue as 
    $$
    \rank(\coker\, A^T)=n-\rank (A) =n-\rank(\mathrm{im}\,A) =\rank(\ker A)  \,,
    $$
    where in the last equality we used the Rank-Nullity Theorem for the linear map $A$. 
\end{proof}

In the absence of gauge freedom, the rank of the solution module vanishes, which perfectly aligns with Proposition \ref{P41} as the rank of any torsion module is zero. Conversely, if $\rank(\coker\, A^T) =r\neq 0$, the same localization argument demonstrates that the solution module harbors a free submodule $\FF \subset \coker\, A^T$ of rank $r$. One might therefore attempt to define physical solutions via the quotient $\coker\, A^T/\FF$; unfortunately, the free submodule $\FF$ is far from unique, meaning this quotient module is ill-defined.\footnote{In physical terms, the arbitrariness in the choice of a free submodule $\FF$ fully  corresponds to the arbitrariness in the choice of  a gauge-fixing condition, as discussed in the next section.} A natural alternative, suggested by Proposition \ref{P41}, is to identify the module of physical solutions with the canonical torsion submodule $\tor(\coker\, A^T)$. The latter is inherently devoid of a free part and naturally recovers the standard solution module for systems without gauge freedom.

An alternative perspective on the module of physical solutions emerges through the lens of the dualization functor. Let us dualize 
the initial segment of the Hilbert resolution (\ref{ResA}) for the module $\coker\, A$. Setting $A_0=A$, we obtain
\begin{equation*}
\xymatrix
{0 \ar[r]& (\coker A)^\ast \ar[r]^-{\pi^\ast}& {\PP^{m}} \ar[r]^{A^T}& {\PP^{n}} \ar[r]^{A_1^T}& {\PP^{m_2}} \ar[r]&  \cdots}\,.
\end{equation*}
Because the dualization functor fails to preserve exactness, the dual sequence is characterized by non-vanishing cohomology modules, known as the {\em extension modules}. Of primary physical interest to us is the first extension module, which corresponds to the junction {$\PP^{n}$}:
\begin{equation}\label{Ext}
\ext^1_\PP(\coker\, A, \PP) :=\frac{\ker A_1^T}{\mathrm{im}\, A^T}\,.
\end{equation}
It is a standard fact of homological algebra that the cohomology module $\ext^1_\PP(\coker \, A, \PP)$ depends  on the underlying $\PP$-module $\coker\, A$ itself and is entirely independent of the specific choice of the Hilbert resolution. Note that for a system without gauge freedom, we may always set $A_1=0$, so that $\ker A_1^T={\PP^{n}}$.  In this case, the extension module exactly reproduces the standard  solution module,  $ \ext^1_\PP(\coker\, A, \PP) \simeq\coker\, A^T $. The next proposition demonstrates that this identifying property holds in general. 

\begin{proposition} There exists a canonical isomorphism\footnote{It is a direct consequence of the Auslander--Bridger duality \cite{AB}. }
    $$
    \ext^1_\PP(\coker A, \PP)\simeq\tor(\coker\,A^T)\,.
    $$
\end{proposition}

\begin{proof}
    
By definition of  the solution module $\coker\, A^T = {\PP^{n}} / \mathrm {im}\, A^T$,  a column vector $v \in {\PP^{n}}$ represents a torsion element in $ \coker\, A^T$ if and only if there exists a non-zero polynomial $r \in \PP$ such that $r  v \in \mathrm{im}\,A^T$. Over the integral domain $\PP$, this is equivalent to stating that $v$ belongs to the image of $A^T$ when localized to the field of fractions $\QQ$, that is, $ v \in (\mathrm{im}\,A^T)_\QQ$. By standard linear algebra over the field $\QQ$, a vector lies in the column space of $A^T$ if and only if it is orthogonal to the kernel of its transpose $(A^T)^T = A$. Applying the localization functor to the exact sequence (\ref{ResA}), we conclude that the kernel of $A$ over $\QQ$ is spanned by the columns of $A_1$. Thus, orthogonality over $\QQ$ translates to the matrix equation over $\PP$:
$$ A_1^T v = 0, $$
which means $v \in \ker A_1^T$. Factoring out the elements that are already zero in $\coker\, A^T$ (i.e., $\mathrm{im}\,A^T$), we find that the torsion submodule is explicitly described as
\begin{equation}\label{t=k/i}
\tor(\coker\, A^T )= \frac{\ker A_1^T}{ \mathrm{im}\,A^T}\,.
\end{equation}
It remains to compare this with the definition of the extension module (\ref{Ext}).
 \end{proof}
 
\section{Gauge fixing}\label{Gfix}
Let us briefly depart from our main narrative to discuss gauge fixing, given its particular importance in physical applications.
 In the presence of gauge freedom, the solution module $\MM=\coker\, A^T$ contains free submodules whose ranks are equal to the rank of 
$\MM$. If $\FF\subset \MM $ is one such free submodule, then the quotient $\MM_\FF=\MM/\FF$ is a torsion module. In physical terms, the choice of a free submodule $\FF\subset \MM$ corresponds to the choice of gauge-fixing conditions for a gauge-invariant system of PDEs.  Therefore,  we will refer to $\FF$ and $\MM_\FF$ as the {\em gauge-fixing} and {\em gauge-fixed} modules, respectively. Since $\FF\cap \tor\, \MM=0$, the canonical projection $\pi: \MM\to\MM_\FF$ defines an embedding   of the torsion submodule in $\MM_\FF$, that is, $$\tor\,\MM  \simeq \pi(\tor\, \MM)\subset \MM_\FF\,.$$ 
In most cases of interest, the module $\MM_\FF$ is strictly  bigger than the module of physical solutions $\tor (\MM)$.  To eliminate unphysical torsion, one usually tries to extend the free module $\FF$ to a (non-free) submodule $\GG\subset \MM$ such that the {canonical projection $\MM\to\MM_\GG=\MM/\GG$ maps $\tor\,\MM$ isomorphically onto $\MM_\GG$}. 
Unfortunately, such an ideal choice for the gauge-fixing module $\GG$ is rarely possible. The argument is straightforward. {Whenever this is the case}, we have a short exact sequence:
\begin{equation}\label{split}
    \xymatrix{ 0\ar[r]&
     \GG\ar[r] &\MM \ar[r]& \tor(\MM)\ar[r]&0\,.
    }
\end{equation}
{Since the composition of} the natural inclusion $i: \tor(\MM)\to \MM$ {with the projection in (\ref{split}) is an isomorphism, $i$ splits this sequence}, so that $\MM=\tor(\MM)\oplus \GG$. In general, however, the solution module $\MM$ does not split into the direct sum of its torsion and  torsion-free parts. 

 Nevertheless, for many practical applications, working with a less restrictive gauge-fixed module $\MM_{\GG}$ turns out to be entirely sufficient. For instance, in the path-integral quantization of gauge theories, it is perfectly adequate to work with the gauge-fixed module $\MM_{\FF}$, which removes only the free part of the solution module. A gauge-fixing submodule $\GG\subset \MM$ is called { \em admissible} if $$ \rank\,\GG=\rank\,\MM    \quad \mbox{and}\quad   \GG\cap \tor (\MM)=0\,.$$ For an admissible gauge, the gauge-fixed solution module $\MM_\GG$ contains an isomorphic copy of $\tor(\MM)$. 

In practical terms, imposing gauge fixing amounts to extending the initial system of PDEs with a set of $k$ new equations $\hat G \varphi=0$. Then, the joint system defines the homomorphism
\begin{equation}\label{AG}
    \xymatrix{ 
     \PP^n\ar[r]^-{\binom{A}{G}} &\PP^m\oplus \PP^k\,,
    }
\end{equation}
where the column block matrix composed of the operator symbols represents  the  extended system. The gauge-fixed solution module is given by $$\MM_\GG={\coker\,(A^T | G^T)}= \frac{\PP^{n}}{\mathrm{im}\,A^T+\mathrm{im}\, G^T} \simeq\frac{\coker\,A^T}{\pi({\mathrm{im}\, G^T})}\,, $$
where $\pi: \PP^n\to \coker\,A^T $ is the canonical projection. The denominator on the right explicitly  identifies the gauge-fixing module $ \GG=\pi({\mathrm{im}\, G^T})  $ 
with the differential constraints $\hat G\varphi=0$. 

\begin{example}\label{Ex51}
    Let us proceed with  the equations for free electromagnetic fields (see Example \ref{Ex1}). The symbol of the source-free system (\ref{EM_eq}) is given by the symmetric matrix
    \begin{equation}\label{AP}
    A_{\mu\nu}(p)=p^2\eta_{\mu\nu}-p_\mu p_\nu\,.
    \end{equation}
    The matrix is degenerate and admits $p^\mu$ as a null-vector, which gives rise simultaneously to gauge invariance and the Noether identity. As a result, the solution module $\MM=\coker\,A^T$ has rank one. In particular, the residue class of the vector $p_\mu$ in $\MM=\PP^d/\mathrm{im}\, A$ is non-zero\footnote{Clearly, the equality $p_\mu=A_{\mu\nu}(p)\lambda^\nu$ is impossible for any polynomial vector $\lambda\in \PP^d$.} and generates a free submodule $\FF\subset \MM$.
    
    In the dual picture, selecting this free submodule corresponds to imposing the Lorenz gauge condition $\partial^\mu A_\mu=0$, whose symbol is represented by the row matrix $L=(p_\mu)$. It is straightforward  to see that the corresponding gauge-fixed module, $\MM_\FF\simeq \coker (A^T | L^T)$, is strictly larger than the module of physical solutions $\tor (\MM)$. Indeed, since the symbols of the field equations (\ref{AP}) and the Lorenz gauge vanish at the origin  $p_\mu=0$,  any  constant nonzero vector $\xi\in \mathbb{R}^d\subset\PP^d$ represents a non-trivial element both in $\MM$ and $\MM_\FF$.
    
    Furthermore, the residue class $[\xi_\mu]\in \MM$ does not  belong to the torsion submodule $\tor(\MM)\subset \MM$. For this to be the case, there would have to exist a non-zero polynomial $r\in \PP$ such that
    $$
    r\xi_\mu=p^2\lambda_\mu-p_\mu p^\nu \lambda_\nu
    $$
    for some  $\lambda\in \PP^d$. Contracting this equality with the vector $p^\mu$ yields $r(p^\mu \xi_\mu)=0$, which is impossible for a non-vanishing $\xi\in \mathbb{R}^d$. Hence, the constant vector $\xi$ defines an element of the gauge-fixed module $\MM_\FF$ that does not originate from $\tor(\MM)$. 

Using the constant vector $\xi$, we can impose a more restrictive gauge-fixing condition by combining the Lorenz gauge $\partial^\mu A_\mu=0$ with the purely algebraic constraint $\xi^\mu A_\mu=0$. For a time-like vector $\xi$ this pair of conditions defines what is known as the {Coulomb} {(or radiation)} gauge. As we have shown above,  the residue class $[\xi_\mu]$ generates a free, rank-one module inside $\MM$. The gauge-fixing module $\GG\subset \MM$ associated with the Coulomb gauge is generated by the  residue classes $[p_\mu]$ and $[\xi_\mu]$ in $\MM$. {The module $\GG$ has rank one, and $\GG\cap\tor(\MM)=0$: if $a p_\mu+b\xi_\mu$ represents a torsion element, then $a p^2+b\,(p\cdot\xi)=0$ by (\ref{t=k/i}), whence (for $d>2$) $a=-c\,(p\cdot\xi)$ and $b=c\,p^2$ for some $c\in\PP$, so that $a p_\mu+b\xi_\mu=c\,A_{\mu\nu}\xi^\nu\in\mathrm{im}\,A$. Thus,} the total module $\GG$ is admissible\bl{,} but it is not free. Indeed, contracting (\ref{AP}) with the vector $\xi$, we obtain:
$$
A_{\mu\nu}\xi^\nu=p^2\xi_\mu-p_\mu(p^\nu\xi_\nu)\,.
$$
Passing to residue classes in the solution module $\MM$ yields the relation:
\begin{equation}\label{syz}
p^2[\xi_\mu]=(p^\nu\xi_\nu)[p_\mu]\,,
\end{equation}
which represents a non-trivial syzygy between the generators $[p_\mu]$ and $[\xi_\mu]$ inside $\MM$. Notice { that}, upon projecting this relation down to the Lorenz-fixed module $\mathcal{M}_{\mathcal{F}}$, where $[p_\mu] = 0$, Eq. (\ref{syz}) tells us that the element $[\xi_\mu]$, considered as a residue class in $\mathcal{M}_{\mathcal{F}}$, satisfies $p^2[\xi_\mu] = 0$.

\end{example}

\section{The number of physical degrees of freedom}\label{S6}
In Sect.~\ref{S4}, we identified the module of physical solutions with the torsion module $\tor(\coker A^T)$. By definition, this module encapsulates the complete algebraic and geometric structure of the gauge-equivalence classes of solutions to the underlying system of PDEs, including the geometric dimension of the Cauchy surface $\Sigma \subset \mathbb{R}^d$ upon which the initial data for the system can be consistently specified. Within the framework of the Ehrenpreis--Palamodov Fundamental Principle \cite{Eh, Pal, JEB}, this connection is realized intrinsically through the support and multiplicity of the module localized over its characteristic variety. 

To explain this in more detail, let us first consider a system without gauge freedom. Every such system $\hat{A}f=0$ is determined by the differential operator whose symbol $A\in \PP^{m\times n}$ has the maximal rank $n\leq m$. The maximal minors of the matrix $A$ generate a non-vanishing zeroth Fitting ideal $\mathrm{Fitt}_0(\MM)\subset \mathrm{Ann}_\PP(\MM)$ of the solution module $\MM=\coker\, A^T$  (see Remark \ref{R1}). Treated as symbols of operators, the elements of  $\mathrm{Ann}_\PP(\MM)$ define scalar differential operators that annihilate all the components of any solution $f=(f_1,\ldots, f_n)^T$ to $\hat{A}f=0$:
$$
\mathrm{Ann}(\MM)\ni a \quad \Longleftrightarrow\quad\hat{a}f_j=0\,.
$$
Applying the Fourier transform $F$ to these equations, one immediately concludes that the image $F(f_j)$ is a distribution supported on the affine algebraic variety in $\mathbb{C}^d$ defined by the ideal $\mathrm{Ann}_\PP(\MM)$. This  variety is called the {\em support} of the solution module $\MM$:
 $$
\mathrm{supp}(\MM)=\big\{p\in \mathbb{C}^d\;\big|\; a(p)=0\,,\; \forall a\in \mathrm{Ann}_\PP(\MM)\big\}\,.
 $$
Since the ideals $\mathrm{Ann}_\PP(\MM)$ and $\mathrm{Fitt}_0(\MM)$ share the same radical, we can equivalently define the support of  $\MM$ as the common zero locus of the maximal minors of its presentation matrix $A$. 
 
As with any algebraic variety, $\mathrm{supp}(\MM)$ may possess singularities and can decompose into irreducible components of different complex dimensions. The maximal dimension of an irreducible component of $\mathrm{supp}(\MM)$ is called the {\em Krull dimension} of the module $\MM$ and is denoted  by $\dim \MM$. 

From a physical perspective,  $\mathrm{supp}(\MM)$ defines the {\em mass-shell} or {\em characteristic variety} of the system, which constrains the momenta of free waves propagating through $d$-dimensional spacetime. Then it is clear that the dimension of the Cauchy surface cannot exceed the dimension of the characteristic variety. Hence, the maximal dimension of the Cauchy surface  is given by 
$$
\dim \Sigma=\dim  \MM\,.
$$

\begin{example} Suppose $d=3$, and consider the overdetermined system of two equations:
$$
\partial_1 f=0\,,\qquad \partial_2 f=0\,.
$$
The general solution to these equations, $f=f(x^3)$, is fully specified by its values on a one-dimensional Cauchy surface $\Sigma\subset \mathbb{R}^3$, e.g., given by $x^1=c_1$ and $x^2=c_2$. 

From an algebraic viewpoint, the symbol of the differential operator is given by the $2\times 1$ matrix $A=(p_1,p_2)^T$. In this case, $\mathrm{Ann}_\PP(\MM)=\mathrm{Fitt}_0(\MM)=\langle p_1, p_2 \rangle$, and $\mathrm{supp}(\MM)\subset \mathbb{C}^3$ represents the affine line $p_1=p_2=0$. Therefore, the Krull dimension of the solution module $\MM$ is equal to $\dim\Sigma=1$.  
\end{example}

\begin{example}
    Let $d=3$ as above, and consider a slightly more complicated example of the overdetermined system:
    $$
    \partial_1\partial_3f=0\,,\qquad \partial_2\partial_3f=0\,.
    $$
    The general solution is easily found to be 
$$
f=f_1(x^1, x^2)+f_2(x^3)\,,
$$
where $f_1$ and $f_2$ are arbitrary functions. This time, restricting the solution to the hyperplane $\Sigma: x^3=c$  does not specify it uniquely, as $f|_\Sigma=f_1(x^1,x^2)+f_2(c)$. The remaining ambiguity is captured by the function $f_2$ of a single variable. To uniquely determine the solution, one must additionally specify its values along a transverse direction, such as the line $x^1=c_1$ and $x^2=c_2$.  

Algebraically, the symbol matrix is $A = (p_1 p_3, p_2 p_3)^T$. The annihilator of the solution module $\MM = \coker\, A^T$ is given by $\mathrm{Ann}_\PP(\MM) = \langle p_1 p_3, p_2 p_3 \rangle$. The characteristic variety is determined by the equations
$$
p_1p_3=0\,,\qquad p_2p_3=0\,.
$$
It decomposes into two irreducible components of different complex dimensions: 
$$
\mathrm{supp}(\MM)=V_1\cup V_2
$$
where $V_1$ is the line $p_1=p_2=0$ and $V_2$ is the plane $p_3=0$. The Krull dimension is determined by the maximal dimension of these components, yielding $\dim \MM = 2$. This perfectly matches the dimension of the main Cauchy surface $\Sigma$, while the lower-dimensional component accounts for the additional line data required to fix $f_2$.
  
\end{example}

Turning to the general case of an underdetermined system, it is natural to conjecture that the maximal dimension of the Cauchy surface $\Sigma$ upon which one can freely prescribe the values $f|_\Sigma$ of a physical solution is equal to the Krull dimension of the torsion module $\tor(\MM)$. Since the annihilator of any finitely-generated torsion module is non-zero, we have the inequality:
$$
\dim \tor(\MM)\leq d-1\,.
$$
A more refined bound can be obtained by imposing gauge-fixing conditions. 
Let $\GG\subset \MM$ be {an admissible} gauge-fixing module, and let $\MM_\GG=\MM/\GG$ be the gauge-fixed solution module. Since $\GG\cap\tor(\MM)=0$, the quotient map  $\MM\to\MM/\GG $
establishes the canonical embedding
\begin{equation*}\label{gen_proof_embed}
\tor(\MM) \subset \MM_\GG \,.
\end{equation*}
Any polynomial $a \in \PP$ that annihilates the larger module $\MM_\GG$ must necessarily annihilate its submodule $\tor(\MM)$, which yields the inclusion of their annihilator ideals $\mathrm{Ann}_\PP(\MM_\GG) \subset \mathrm{Ann}_\PP(\tor(\MM))$. Since a smaller ideal imposes fewer algebraic constraints, it defines a geometrically larger zero locus. Taking the maximal dimensions of their associated varieties immediately implies:
\begin{equation*}\label{gen_proof_ineq1}
\dim \tor(\MM) \leq \dim \MM_\GG \,.
\end{equation*}
In other words, any admissible gauge-fixing condition cannot diminish the dimension of the maximal Cauchy surface. 

In relativistic field theory, physical spacetime is often  modeled by the Minkowski space $\mathbb{R}^{1,d-1}$, which serves as the base space for relativistic wave equations and splits into a one-dimensional physical time and a $(d-1)$-dimensional physical space. A field theory is called {\em topological} if its equations of motion yield a characteristic variety of dimension strictly less than $d-1$. For topological field theories, the standard initial-value problem on a spatial hypersurface is ill-posed because the dimension of the maximal Cauchy surface falls short of the  spatial dimension. As a result, the physical degrees of freedom are not uniformly distributed over the spatial manifold; instead, they are supported on surfaces of positive codimension. In the physics literature, this situation is characterized as having no {\em propagating degrees of freedom}. In what follows, we restrict ourselves exclusively to systems with propagating degrees of freedom, assuming that $$\dim \tor(\MM)=d-1\,.$$ In geometrical terms, this condition requires the characteristic variety $ \mathrm{supp}(\tor(\MM))$ to contain irreducible components of codimension one.

\begin{example}\label{Ex63} Consider our running example of the free electromagnetic field, where the symbol matrix $A$  is given by (\ref{AP}). To compute the Krull dimension of the module of physical solutions $\tor(\coker\,A^T)$ we first identify its annihilator. It follows from definition (\ref{t=k/i}) that an element $\varphi\in \PP^d$ represents a physical solution {if and only if} $p^\mu\varphi_\mu=0$; for such $\varphi$, there exists a nonzero polynomial 
$r\in \PP$ such that 
\begin{equation}\label{rf}
    r\varphi_\mu =A_{\mu\nu}(p)\lambda^\nu\,,
\end{equation}
for some $\lambda\in \PP^d$. If $\varphi$ is divisible by $p^2$, i.e., $\varphi_\mu=p^2\phi_\mu$,  then $p^\mu\phi_\mu=0$ and $\varphi_\mu=A_{\mu\nu}(p)\phi^\nu\in \mathrm{im}\,A^T$. Hence, such a $\varphi$ represents the zero element in $\tor(\MM)=\mathrm{ker}\, A^T_1/\mathrm{im}\,A^T$. Otherwise, the general solution to (\ref{rf}) is given by $\lambda^\mu =a\varphi^\mu+b p^\mu$ and $r=p^2 a$ 
for arbitrary polynomials $a,b\in\PP$. Consequently, the desired  annihilator $\mathrm{Ann}_\PP(\tor(\MM))$ is the principal ideal generated by the polynomial $p^2$. The corresponding  mass-shell constraint $p^2=0$ defines a $(d-1)$-dimensional cone in $\mathbb{C}^d$, which yields  $\dim \tor(\MM)=d-1$. 
 
\end{example}

Having identified the dimension of the Cauchy surface $\Sigma$ with the Krull dimension of the torsion module $\NN=\tor(\MM)$, one can naturally look for the number of independent Cauchy data required to uniquely fix a physical field configuration.   In the absence of lower-dimensional components  within the primary decomposition of $\NN$, these data must uniquely determine a solution to the underlying PDE system up to gauge transformations. It turns out that this counting is governed by another crucial invariant of the module of physical solutions $\NN$, known as its {\em multiplicity}. Formally, for a module of codimension one, the multiplicity is given by the weighted sum:
\begin{equation}\label{e}
    e(\NN)=\sum_{i=1}^r \ell_{\PP_{\langle g_i\rangle}}(\NN_{\langle g_i\rangle})\deg g_i\,.
\end{equation}
The sum runs over all irreducible components of $\mathrm{supp}(\NN)$ of codimension one; each component is cut out by an irreducible polynomial $g_i$ of  degree $\deg g_i$. 
The corresponding weights $\ell_{\PP_{\langle g_i\rangle}}$ denote the {\em length} of the localized module $\NN_{\langle g_i\rangle}$ over the local ring $\PP_{\langle g_i\rangle}$ at the prime ideal $\langle g_i\rangle$.
A brief discussion of these algebraic structures and their physical interpretation is provided in Appendix \ref{AppB}. Now, the number $N$ of independent Cauchy data in question, or the {\em number of physical degrees of freedom}, is given simply by 
\begin{equation}
\label{eq:Nphys=e}
    N_{\mathrm{phys}}=e(\NN)\,.
\end{equation}

Despite its theoretical elegance, formula~\eqref{e} is often cumbersome for practical computations, primarily because it requires determining the annihilator ideal $\mathrm{Ann}_\PP(\NN)$ and finding its primary decomposition. Fortunately, two alternative approaches exist to evaluate the multiplicity $e(\NN)$ of the module of physical solutions. The first method utilizes the machinery of the aforementioned Fitting ideals, while the second relies on the computation of Hilbert series. Both techniques are detailed in the subsequent sections.

\section{Physical degrees of freedom via Fitting ideals}\label{S7}

Let $\MM = \coker A^T$ be a finitely generated $\PP$-module defined by the {$n \times m$} presentation matrix $A^T$ (where $A \in \PP^{m \times n}$ is the symbol matrix of the differential operator). The properties of such a module can be effectively characterized by a canonical, increasing sequence of ideals known as the {\em Fitting ideals} of $\MM$. For each integer $k \ge 0$, the $k$-th Fitting ideal $\mathrm{Fitt}_k(\MM) \subset \PP$ is defined as the ideal generated by all $(n-k) \times (n-k)$ minors of the matrix $A$. By convention, if $n-k > \min(m, n)$, we set $\mathrm{Fitt}_k(\MM) = 0$, and if $n-k \le 0$, we set $\mathrm{Fitt}_k(\MM) = \PP$. This definition yields a well-defined sequence of ideals:
\begin{equation}\label{eq:fitt_chain}
    \mathrm{Fitt}_0(\MM) \subset \mathrm{Fitt}_1(\MM) \subset \mathrm{Fitt}_2(\MM) \subset \dots \subset \PP\,.
\end{equation}
Crucially, while the matrix $A$ depends on the choice of field variables and equations used to represent the system, the ideals $\mathrm{Fitt}_k(\MM)$ themselves are intrinsic invariants of the solution module $\MM$. For instance, the minimal index $k$ for which $\mathrm{Fitt}_k(\MM)\neq 0$ is equal to the rank of the solution module $r=\rank\, \MM$, which in turn counts the number of gauge symmetries (see Proposition~\ref{P44}). Furthermore, it is precisely this first non-vanishing ideal $\mathrm{Fitt}_r(\MM)$ that encapsulates the complete  information regarding the number of physical degrees of freedom $e(\NN)$ as will be shown below. 

Since each Fitting ideal $\mathrm{Fitt}_k(\MM)$ is generated by a specific set of $(n-k) \times (n-k)$ minors, one can naturally consider their greatest common divisor, denoted by $\Delta_k$. This polynomial is uniquely determined by $\MM$ up to a non-zero constant factor and generates a principal ideal $\langle \Delta_k \rangle \subset \PP$. By convention, for $\mathrm{Fitt}_k(\MM) = 0$, we set $\Delta_k = 0$. Then the ascending chain of the Fitting ideals \eqref{eq:fitt_chain} induces the corresponding chain of inclusions for the principal ideals:
\begin{equation*}\label{eq:div_chain}
    \langle \Delta_0 \rangle \subset \langle \Delta_1 \rangle \subset \langle \Delta_2 \rangle \subset \dots \subset \PP\,.
\end{equation*}
The polynomials $\Delta_k$ are known as the {\em determinant divisors} of the module $\MM$. The most important of them is the first non-zero polynomial $\Delta_r$, called the {\em elementary divisor} of the module $\MM$. The corresponding principal ideal $\langle \Delta_r \rangle \subset \PP$ is conventionally designated as the {\em divisor} of the solution module $\MM$ and denoted by $\mathrm{div}\,\MM$. In the dual picture, the polynomial $\Delta_r(p)$ defines a fundamental wave operator $\Delta_r(\partial)$ that governs the propagation of the physical modes. The following theorem provides a practical recipe for computing the number of physical degrees of freedom.

\begin{theorem}\label{Th3}
Let $A$ be the symbol matrix of a PDE system,  $r=\rank\, \MM$ be the rank of its solution module, 
and $\NN=\tor(\MM)$ be the module of the physical solutions.  Then
\begin{equation}\label{edeg}
\boxed{\quad N_{\mathrm{phys}}= e(\NN)=\deg \stackrel{}{\Delta_r}\,,\quad}
\end{equation}
i.e., the number of physical degrees of freedom is equal to the degree of the elementary divisor $\Delta_r$. 
\end{theorem}

The proof can be found in Appendix \ref{proof}. {Note that $n-r=\rank A$ (see the proof of Proposition~\ref{P44}), so that $\Delta_r$ is, up to a constant factor, the greatest common divisor of all minors of $A$ of the maximal non-vanishing size $\rank A$.} 

The ring of complex polynomials $\PP = \mathbb{C}[p_1, \dots, p_d]$ admits two natural involutions: the complex conjugation $f \mapsto f^*$ (which conjugates the coefficients of the polynomial) and the inversion $f(p) \mapsto f(-p)$. The latter arises as a consequence of the formal adjoint of the partial derivative operator, $\partial^\dag = -\partial$, under integration by parts. Combining these involutions with matrix transposition, to each matrix symbol $A(p)$ one can associate the matrices $A^T(p)$, $A^\dag(p) = (A^*(p))^T$, $A^T(-p)$, and $A^\dag(-p)$. Depending on the choice of the base field ($\mathbb{R}$ or $\mathbb{C}$) for the physical fields, the latter two matrices can be interpreted as the symbols of the formally adjoint differential operators to the original operator $A(\partial)$. Since the degree of the elementary divisor $\Delta_r$ is obviously invariant under all these involutions, we immediately arrive at the following result, which was conjectured in {\cite[Conj.~4.16]{LP}}. 

\begin{cor}
The PDE systems defined by the matrix symbols $A(p)$, $A^T(p)$, $A^T(-p)$, and $A^\dag(-p)$ possess the same number of physical degrees of freedom. 
\end{cor}

We stress that the equality of the physical degrees of freedom for formally adjoint systems of PDEs does not imply that the corresponding solution modules are isomorphic to each other.

Let us illustrate the above theorem with several examples of physical interest. 

\begin{example}\label{Ex73}
The Proca equations for a massive vector field $A_\mu$ in $d$-dimensional Minkowski space have the form 
\begin{equation*}
    (\square + m^2)A_\mu -\partial_\mu\partial^\nu A_\nu=0\,.
\end{equation*}
The corresponding matrix symbol $A(p)=\left((p^2+m^2)\eta_{\mu\nu}-p_\mu p_\nu\right)$ is nondegenerate provided that $m\neq 0$. Therefore, the field equations possess neither gauge freedom nor Noether identities. Naively, one could expect that a system of $d$ second-order differential equations with a nondegenerate symbol describes $2d$ propagating degrees of freedom. This supposition, however, is incorrect. Applying Sylvester's determinant theorem\footnote{$\det(I + uv^T) = 1 + v^Tu$ for arbitrary column vectors $u$ and $v$.} to the matrix $A(p)$, we readily find
\begin{equation*}
    \Delta_0(p)=\det A(p)=m^2(p^2+m^2)^{d-1}\,.
\end{equation*}
According to formula (\ref{edeg}), this implies $2(d-1)$ physical degrees of freedom or, equivalently, $d-1$ physical polarizations. This is the correct number of propagating polarizations for a massive spin-one field in $d$ dimensions. 

Setting $m=0$, we obtain the equations for the massless vector field (see, Example \ref{Ex1}). In this case, $\Delta_0=0$ since the matrix symbol $A(p)=(p^2\eta_{\mu\nu}-p_\mu p_\nu)$ admits an obvious null-vector $p^\mu$. Therefore, we need to evaluate all $(d-1)\times(d-1)$ minors of $A(p)$. Up to a sign, these minors are given by the elements of the adjugate matrix $A^{\mathrm{adj}}$, whose entries are the cofactors of $A$. 

For any square matrix, the fundamental identity $A \cdot A^{\mathrm{adj}} = \det(A) \cdot I$ holds. Since $\det A = 0$, we have $A \cdot A^{\mathrm{adj}} = 0$, which implies that the columns of the adjugate matrix must belong to the kernel of $A$. Because the kernel of $A$ is spanned by the momentum vector $p^\mu$, the adjugate matrix has rank one and can be factored as the outer product
\begin{equation}\label{adj_form}
    A^{\mathrm{adj}}_{\mu\nu} = C \cdot p_\mu p_\nu
\end{equation}
for some scalar polynomial factor $C$. To determine $C$, we invoke Jacobi's formula for the trace of the adjugate matrix, which yields $\mathrm{Tr}(A^{\mathrm{adj}}) = \frac{d}{dt} \det(A + t \eta)\big\vert_{t=0}$. Using Sylvester's determinant identity, the perturbed determinant evaluates to
\begin{equation*}
    \det(A + t \eta) = \det\left((p^2 + t)\eta_{\mu\nu} - p_\mu p_\nu\right) = t (p^2 + t)^{d-1}\,.
\end{equation*}
Differentiating with respect to $t$ and setting $t=0$ gives
\begin{equation*}
    \mathrm{Tr}\big(A^{\mathrm{adj}} \big)= \frac{d}{d t} \left[ t (p^2 + t)^{d-1} \right] \bigg\vert_{t=0} = (p^2)^{d-1}\,.
\end{equation*}
On the other hand, taking the trace of Eq.~(\ref{adj_form}) via contraction with $\eta^{\mu\nu}$ yields $\mathrm{Tr}(A^{\mathrm{adj}}) = C p^2$. Equating the two expressions for the trace immediately yields $C = (p^2)^{d-2}$. Thus, the adjugate matrix is given by
\begin{equation*}
    A^{\mathrm{adj}}_{\mu\nu} = (p^2)^{d-2} p_\mu p_\nu\,.
\end{equation*}
The greatest common divisor of its elements is equal to $\Delta_1 = (p^2)^{d-2}$. By formula (\ref{edeg}), this implies $2(d-2)$ physical degrees of freedom or, equivalently, $d-2$ propagating polarizations.
\end{example}

\begin{example}\label{Ex74} As a less trivial example, we consider the curvature-squared extension of the Hilbert--Einstein action:
\begin{equation}\label{Sg}
 S[g]=\int d^4x\sqrt{-g}\,
       (R+a R^2+b R_{\mu\nu}R^{\mu\nu})\,.
\end{equation}
Here, $R_{\mu\nu}$ and $R$ denote the Ricci and the scalar curvature of the metric tensor $g_{\mu\nu}$, respectively, and $a, b\in\mathbb{R}$ are parameters.  This model is  widely known as $R^2$-gravity. Assuming that the flat metric is a regular solution to the field equations, we can evaluate the number of physical degrees of freedom for the model (\ref{Sg}) by linearizing the Euler--Lagrange equations around the Minkowski background. Writing $g_{\mu\nu}=\eta_{\mu\nu}+h_{\mu\nu}$, where $\eta_{\mu\nu}$ is the constant Minkowski metric used to raise and lower indices, the linearized equations read
\begin{equation*}\label{eq:quadratic-gravity}
 (A_{a,b}h)_{\mu\nu}:= (1+b\square)G^L_{\mu\nu}
 +(2a+b)(\eta_{\mu\nu}\square-\partial_\mu\partial_\nu)R_L=0\,,
\end{equation*}
where $G^L_{\mu\nu}=R^L_{\mu\nu}-\frac12\eta_{\mu\nu}R_L$, $R_L=\eta^{\mu\nu}R^L_{\mu\nu}$, and the linearized Ricci tensor is given by
\begin{equation*}
R^L_{\mu\nu} = \frac{1}{2} \left( \partial_\mu \partial_\alpha h^\alpha{}_\nu + \partial_\nu \partial_\alpha h^\alpha{}_\mu - \partial_\mu \partial_\nu h - \square h_{\mu\nu} \right) \,.
\end{equation*}
 In four spacetime dimensions, this yields ten fourth-order differential equations for the ten  components of the symmetric tensor $h_{\mu\nu}$. Since the gauge symmetries of the action (\ref{Sg}) are exhausted solely by diffeomorphisms, the rank of the  symbol matrix $A_{a,b}(p)\in \PP^{10\times 10}$ equals six for all $a,b\in \mathbb{R}$. A direct computation using  \texttt{Macaulay2} yields 
the following expression for the $R^2$-gravity divisor: 
\begin{equation*}
     \Delta_6(a,b)= (p^2)^2(1+b p^2)^5 \big(1-2(3a+b)p^2\big)  \,.
\end{equation*}
The resulting degree $D=\deg \Delta_6(a,b)$, which corresponds to the number of physical degrees of freedom, is summarized in Table \ref{tab:example}. 
\begin{table}
\centering
\caption{\label{tab:example}  The number of propagating modes in $R^2$-gravity. The numbers $2$, $5$, and $1$ refer to the massless spin-two, massive spin-two,
and scalar sectors, respectively. }
\begin{tabular}{lll} 
\hline 
Parameters & $D$ & Number of propagating modes \\ 
\hline 
$b\ne0$, $3a+b\ne0$ & $16$ & $8=2+5+1$ \\ 
$b=0$, $a\ne0$ & $6$ & $3=2+1$ \\ 
$3a+b=0$, $b\ne0$ & $14$ & $7=2+5$ \\ 
$a=b=0$ & $4$ & $2$ \\ 
\hline 
\end{tabular} 
\end{table}
This computation fully agrees with the results obtained by other methods \bl{\cite{Stelle, BL1987}.}

\end{example}

For large systems of differential equations or multicomponent fields with complex tensor structures, the direct evaluation of all relevant minors and the subsequent computation of their greatest common divisor can become a highly formidable task that typically requires the use of specialized computer algebra packages. Under these circumstances, the alternative method proposed in the next section may provide a more efficient approach.

\section{Physical degrees of freedom via Hilbert series}\label{S8}

The analysis of any system of PDEs inherently begins with the determination of its structural type—whether the system is overdetermined, underdetermined, or exhibits a combination of both traits. This classification critically involves identifying the system's gauge symmetries and Noether identities, as well as the higher-order chains of reducibility (syzygies) among them. Beyond its fundamental role in classical PDE theory, this preparatory step serves as an essential prerequisite for implementing the BRST quantization formalism in gauge theories \cite{HT}, \cite{KLS}. Below, we demonstrate that the data obtained from this analysis can also be directly utilized to count physical degrees of freedom or, in algebraic terms, to compute the multiplicity of the torsion module (\ref{e}).

For a linear system of PDEs with the symbol matrix $A$, the structure of gauge symmetries is completely described by the Hilbert resolution
\begin{equation}\label{GS}
    \xymatrix{ 0\ar[r]&
     \PP^{n_{N}}\ar[r]^{A_{N-1}}&\cdots \ar[r]&\PP^{n_2}\ar[r]^{A_1}& \PP^{n_1}\ar[r]^-{A}&\PP^{m_1}\ar[r]&\mathrm{coker}\, A\ar[r]&0
    }
\end{equation}
of the module $ \mathrm{coker}\, A  $. The ranks $n_1$ and $m_1$ are {equal to} the number of fields and the number of field equations, respectively, i.e., $n_1=n$ and $m_1=m$.\footnote{In BRST theory \cite{HT}, the higher free modules on the left correspond to the so-called ``ghost-for-ghost'' fields. }
Similarly, the presence of the Noether identities gives rise to the compatibility complex of the solution module:
\begin{equation}\label{NI}
    \xymatrix{ 0\ar[r]&
     \PP^{m_{M}}\ar[r]^-{{A_{1-M}}}&\cdots \ar[r]&\PP^{m_2}\ar[r]^{A_{-1}}& \PP^{m_1}\ar[r]^-{A^T}&\PP^{n_1}\ar[r]&\mathrm{coker}\, A^T\ar[r]&0
    }
\end{equation}
Applying the dualization functor to (\ref{GS}) yields another chain of homomorphisms
\begin{equation}\label{GSD}
\xymatrix
{0 \ar[r]& (\coker\, A)^\ast \ar[r]& \PP^{m_1} \ar[r]^{A^T}& \PP^{n_1} \ar[r]^{A_1^T}& \PP^{n_2} \ar[r]&  \cdots}\,,
\end{equation}
which is not generally exact. The cohomology modules of this complex,
\begin{equation*}
    \mathrm{Ext}^i_{\PP}( \coker\, A,\PP) =\frac{\ker A^T_i}{\mathrm{im}\, A^T_{i-1}}\,,\qquad i=1,2,\ldots\,,
\end{equation*}
are called the {\em extension modules} of $\coker\, A$ (where $A^T_0:= A^T$). Significantly, these cohomology modules do not depend on the choice of the Hilbert resolution (\ref{GS}), and the first extension module   $\mathrm{Ext}^1_{\PP}( \coker\, A,\PP)$ is isomorphic to the module of physical solutions, as explained in Sec.~\ref{S4}.

Since the complexes (\ref{NI}) and (\ref{GSD}) share the same homomorphism $A^T: \PP^{m_1}\to \PP^{n_1}$, they can be naturally spliced into a larger complex:
\begin{equation}\label{2SR}
\mathbf{F}: \xymatrix
{\cdots \ar[r]& \PP^{m_2} \ar[r]^{A_{-1}}& \PP^{m_1} \ar[r]^{A^T}& \PP^{n_1} \ar[r]^{A_1^T}& \PP^{n_2} \ar[r]&  \cdots}\,.
\end{equation}
We will refer to this complex as the {\em two-sided resolution} of the homomorphism $A^T$. By construction, $\mathbf{F}$ is exact at all terms to the left of $\PP^{n_1}$, and its dual complex $\mathbf{F}^\ast$ inherits the corresponding exactness properties, thereby defining a two-sided resolution for the transpose operator $A$ as well. Crucially, both complexes become fully exact upon localization at the field of fractions $\QQ$. This property follows directly from the exactness of the localization functor and its commutativity with dualization. Since the Euler characteristic of the localized exact complex $\mathbf{F}_\QQ$ vanishes, the ranks of the constituent free modules satisfy the following alternating sum identity:
\begin{equation}\label{m=n}
    \sum_{i=1}^M(-1)^i m_i=\sum_{i=1}^N (-1)^in_i\,.
\end{equation}

To extract the desired information about the cohomology module $\mathrm{Ext}^1_{\PP}( \coker\, A,\PP)$, we will apply to $\mathbf{F}$ the machinery of Hilbert functions. The underlying idea is to decompose the complex (\ref{2SR}) into a direct sum of complexes of finite-dimensional vector spaces. This approach is straightforward when the homomorphism $A^T$ is homogeneous with respect to the polynomial degree, as the grading naturally descends to the components of the complex. The general inhomogeneous case is more involved, so we consider these two cases separately.

\subsection{Homogeneous systems}\label{HS}
The polynomial ring $\PP=\mathbb{C}[p_1,p_2,\ldots, p_d]$ possesses a natural grading given by the standard monomial degree, so that all the generators $p_\mu$ have degree one.\footnote{In general, one may prescribe different degrees $\deg p_\mu\in \mathbb{Z}$ for different generators $p_\mu$. From the physical viewpoint, prescribing a degree
corresponds to the choice of units for the formal variables $p_\mu$, the so-called {\em mass dimension}. With relativistic field theory in mind, where all
the coordinates $x^\mu$ and their conjugate momenta $p_\mu$ have the same physical units, we stick to the simplest choice $\deg p_\mu=1$.} Consequently, the ring decomposes as
\begin{equation*}
    \PP=\bigoplus_{i=0}^\infty \PP_i\,,\qquad \PP_i\cdot \PP_j\subset\PP_{i+j}\,,\qquad \dim_{\mathbb{C}}\PP_i=\binom{i+d-1}{d-1}\,,
\end{equation*}
where each complex subspace $\PP_i$ is spanned by the monomials of degree $i$.

A $\PP$-module $\MM$ is called graded if it decomposes into a direct sum $\MM=\bigoplus_{k\in \mathbb{Z}}\MM_k$ of complex vector spaces such that $\PP_i\cdot \MM_k\subset \MM_{i+k}$. To any graded module $\MM$, one can associate a {\em shifted} graded module $\MM(\ell)$ whose homogeneous components are given by $\MM(\ell)_k=\MM_{k+\ell}$.

A homomorphism $\phi: \MM\to \NN$ between two graded modules $\MM$ and $\NN$ is said to be homogeneous of degree $\ell$ if $\phi(\MM_k)\subset \NN_{k+\ell}$. Clearly, any such homomorphism $\phi$ defines, and is uniquely determined by, degree-zero homomorphisms of the shifted modules:
\begin{equation*}
    \phi': \MM(-\ell)\to \NN\,,\qquad \phi'':\MM\to \NN(\ell)\,.
\end{equation*}

In what follows, we will deal only with finitely generated modules $\MM$. In this case, $\dim_\mathbb{C}\MM_k<\infty$ for all $k \in \mathbb{Z}$. The dimensions of all the graded components can be conveniently organized into a single generating function,
\begin{equation*}
    H_\MM(z) = \sum_{k\in\mathbb{Z}} (\dim_\mathbb{C}\MM_k)\, z^k\,,
\end{equation*}
which is called the {\em  Hilbert series}  for the module $\MM$. In particular, one can easily find that
\begin{equation}\label{HP}
H_{\PP(\ell)}(z)=\sum_{k=-\ell}^\infty \binom{k+\ell+d-1}{d-1}z^k=\frac{z^{-\ell}}{(1-z)^d}\,.
\end{equation}
A remarkable feature of the Hilbert series is its additivity property. Specifically, for any short exact sequence of graded modules and degree-zero homomorphisms,
$$
\xymatrix{0\ar[r]& \MM' \ar[r]&\MM \ar[r] &\MM'' \ar[r]& 0}\,,
$$
the Hilbert series of the middle module is the sum of those of the outer modules,\footnote{This property stems directly from the dimension formula for finite-dimensional vector spaces, $\dim_\mathbb{C}\MM_k = \dim_\mathbb{C}\MM'_k + \dim_\mathbb{C}\MM''_k$, to which any short exact sequence of graded modules restricts at each fixed degree $k \in \mathbb{Z}$.}
\begin{equation}\label{add}
    H_{\MM}(z) = H_{\MM'}(z) + H_{\MM''}(z)\,.
\end{equation}
In particular, this additivity holds for the direct sum $\MM=\MM'\oplus \MM''$.
By decomposing a longer complex into a chain of short exact sequences, it follows immediately that for any finite complex of finitely generated graded modules,
\begin{equation}\label{CC}
\mathcal{C}: \xymatrix
{\cdots \ar[r]& \MM_{n-1} \ar[r]^-{\partial_n}& \MM_n\ar[r]^-{\partial_{n+1}} & \MM_{n+1} \ar[r]&  \cdots}\,,
\end{equation}
the alternating sum of their Hilbert series is identically equal to the alternating sum of the Hilbert series of its cohomology modules:
\begin{equation}\label{EPA}
    \sum_{n} (-1)^n H_{\MM_n}(z) = \sum_{n} (-1)^n H_{H_n(\mathcal{C})}(z)\,.
\end{equation}
Here, $H_n(\mathcal{C})$ denotes the $n$-th cohomology module of the complex (\ref{CC}), with the grading naturally inherited from the modules $\MM_n$.

By the famous  { Hilbert--Serre Theorem} \cite{Eisenbud}, for any finitely generated graded module, the series $H_\MM(z)$ evaluates to a rational function of the form
\begin{equation}\label{delta}
    H_\MM(z) = \frac{P(z)}{(1-z)^\Delta}\,,
\end{equation}
where $\Delta\le d$ and $P \in \mathbb{Z}[z, z^{-1}]$ is a Laurent polynomial with $P(1)\neq 0$. Furthermore, the invariants $\Delta =\dim \MM$   and  $P(1) =e(\MM)$  are identified with the Krull dimension and the multiplicity of the graded module $\MM$, respectively.

In order to apply the above considerations to our two-sided resolution (\ref{2SR}), we assume that the transpose $A^T=(a_{ij})$ of the symbol matrix consists of homogeneous polynomials $a_{ij}$ and defines a degree-zero homomorphism $A^T:\GG^{m_1}\to \GG^{n_1}$ between free graded modules. Specifically, there must exist integers $t_i, s_j\in \mathbb{Z}$ such that $\deg a_{ij}=t_i-s_j$. Then, the graded free modules $\GG^{m_1}$ and $\GG^{n_1}$ are explicitly realized as the direct sums of shifted copies of the polynomial ring:
$$
\GG^{m_1}=\PP(s_1)\oplus\cdots\oplus \PP(s_{m_1})\quad\text{and}\quad \GG^{n_1}=\PP(t_1)\oplus\cdots\oplus \PP(t_{n_1})\,.
$$
By the graded version of the Hilbert Syzygy Theorem {\cite[Thm.~1.13]{Eisenbud}}, the homomorphism $A^T:\GG^{m_1}\to \GG^{n_1}$ admits a graded two-sided resolution
\begin{equation}\label{G2SRhom}
 \mathbf{G}:
 \xymatrix
{\cdots\ar[r]&  \GG^{r_{-1}} \ar[r]^{A_{-1}}& \GG^{r_{0}} \ar[r]^{A^T}& \GG^{r_{1}} \ar[r]^{A_1^T}& \GG^{r_2} \ar[r] & \cdots}
\end{equation}
composed of degree-zero homomorphisms. Here, we introduced a uniform notation for the ranks of free graded modules, so that $r_0=m_1$ and $r_{1}=n_1$. As in the ungraded case, the resolution $\mathbf{G}$ is bounded from the left and right.
Applying formula (\ref{EPA}) yields
\begin{equation}\label{H=H}
       \sum_i (-1)^iH_{{\GG^{r_i}}}(z)= \sum_{i\geq 1} (-1)^i H_{\mathcal{E}_{i}}(z),
\end{equation}
where $\mathcal{E}_i:=\mathrm{Ext}_\PP^{i}(\coker\, A,\PP)$. The left-hand side of this equality is easily evaluated using the additivity of the Hilbert series. The graded structure of each free module in $\mathbf{G}$ is compactly encoded by its {\em Betti numbers} $\beta_{ji}$ defined by the rule:
\begin{equation}\label{Fr}
\GG^{r_i}=\bigoplus_j\PP(-j)^{\beta_{ji}}\,.
\end{equation}
In other words, $\beta_{ji}$ {is the number of basis elements of degree $j$ in $\GG^{r_i}$}. Using (\ref{HP}) and (\ref{add}), one can find
\begin{equation*}
H_{\GG^{r_i}}(z)=\frac{P_i(z)}{(1-z)^d}\,,\qquad P_i(z)=\sum_j \beta_{ji}z^j
\end{equation*}
By additivity, the left-hand side of (\ref{H=H}) reduces to the rational function
\begin{equation}\label{BP}
    \frac{P(z)}{(1-z)^d}\,, \quad \mbox{where}\quad P(z)=\sum_{i,j}(-1)^i\beta_{ji}z^j\,,
\end{equation}
which  is completely determined by the Betti numbers of the two-sided resolution {$\mathbf{G}$} of the homomorphism $A^T$.

Turning to the right-hand side of formula (\ref{H=H}), we observe that it represents the alternating sum of the Hilbert series for the extension modules $\mathcal{E}_i$.
Among these modules, only the first module $\mathcal{E}_1=\mathrm{Ext}^1_\PP(\coker\, A,\PP)$ admits a direct interpretation as the module of physical solutions; its Krull dimension and multiplicity define, respectively, the dimension of the Cauchy  surface and the number of independent initial  data to be specified on it.  At first glance, extracting  the number of physical degrees of freedom $e(\mathcal{E}_1)$ from (\ref{H=H})  appears problematic due to the intervening contributions from the higher extension modules. The difficulty is neatly circumvented by the following  dimension bound:
\begin{equation} \label{DEB}
    \dim \mathcal{E}_i\leq d-i\,.
\end{equation}
This inequality implies that for all higher extension modules ($i > 1$), the Krull dimension is bounded above by $\dim \mathcal{E}_i \leq d - 2$. By the Hilbert--Serre Theorem, the pole order of their Hilbert series (\ref{delta}) at $z=1$ is at most $d-2$. A short proof of (\ref{DEB}) is presented in Appendix \ref{AppC}; see also \cite[Ch. 2, Prop. 5.23]{JEB}.

Consequently, if we multiply both sides of Eq. (\ref{H=H}) by $(1-z)^{d-1}$ and take the limit as $z \to 1$, all contributions from the higher modules $\mathcal{E}_i$ vanish identically. This asymptotic filtering isolates the first extension module, directly yielding:
\begin{equation}\label{limold}
    e(\mathcal{E}_1) = -\lim_{z\to 1}  \frac{P(z)}{1-z}=P'(1) \,.
\end{equation}
To justify this limit, we need to show that $P(1)=0$. This readily follows from (\ref{m=n}) and the definition (\ref{Fr}). Indeed,
\begin{equation}\label{P1}
P(1)=\sum_{i,j}(-1)^i\beta_{ji}=\sum_i(-1)^i r_i=0\,,
\end{equation}
while for the derivative, we obtain
$$
P'(1)=\sum_{i,j}(-1)^i j\beta_{ji}\,.
$$
Thus, the number of physical degrees of freedom is completely localized and is determined solely by the Betti numbers of any graded two-sided resolution {$\mathbf{G}$}:
\begin{equation}\label{N1}
     \boxed{ \quad N_{\mathrm{phys}}=e(\mathcal{E}_1)=\sum_{i,j}^{}(-1)^i j\beta_{ji}\quad}
\end{equation}
The condition (\ref{P1}) also ensures independence from the shift of grading, meaning that the shifted complex $\mathbf{G}(\ell)$ computes the same multiplicity  (\ref{N1}).

In relativistic field theory, homogeneous systems of PDEs naturally describe massless fields. The underlying scale invariance of such theories rules out characteristic mass scales or dimensionful constants in the field equations.
\begin{example}
    For the free electromagnetic field in $d$ dimensions,  all elements of the symbol matrix $A_{\mu\nu}(p) = p^2 \eta_{\mu\nu} - p_{\mu}p_{\nu}$ are given by quadratic monomials.
    This allows us to treat it as a zero-degree homomorphism from $\PP(-2)^d$ to $\PP(0)^d$. The null-vector of this matrix $(p^\mu)$, being also homogeneous, defines  the symbol matrices of the gauge symmetry generator and the Noether identities. The graded two-sided resolution then takes  the form:
$$
\xymatrix{0\ar[r]&\PP(-3)\ar[r]&\PP(-2)^d\ar[r]&\PP(0)^d\ar[r]&\PP(1)\ar[r]&0}\,.
$$
Substituting the corresponding Betti numbers into (\ref{N1}), we obtain the number of physical degrees of freedom
\begin{equation}\label{NEM}
N_{\mathrm{phys}}=- 3\cdot 1+2\cdot d-0\cdot d-1\cdot 1=2(d-2)\,.
\end{equation}
This perfectly matches our findings presented in Example \ref{EB2}.
\end{example}

\begin{example}
    Consider the Maxwell equations for the free electromagnetic field in terms of the field strength tensor $F_{\mu\nu}=-F_{\nu\mu}$. Here, we restrict ourselves to four spacetime dimensions ($d=4$). Then the field equations read
    \begin{equation}
        T_\mu:=\partial^\nu F_{\mu\nu}=0\,,\qquad \tilde T_\mu:=\partial^\nu \tilde F_{\mu\nu}=0\,,
    \end{equation}
where $\tilde F_{\mu\nu}=\varepsilon_{\mu\nu\alpha\beta}F^{\alpha\beta}$ is the Hodge-dual to $F_{\mu\nu}$.
These equations possess no gauge freedom but admit a pair of Noether identities:
$$
\partial^\mu T_\mu\equiv 0\,,\qquad \partial^\mu \tilde T_\mu\equiv 0\,.
$$
Prescribing all six components of the tensor $F_{\mu\nu}$ mass-dimension zero, we arrive at the following two-sided resolution:
$$
\xymatrix{0\ar[r]&\PP(-2)^2\ar[r]&\PP(-1)^8\ar[r]&\PP(0)^6\ar[r]&0}\,.
$$
By formula (\ref{N1}),
\begin{equation*}
N_{\mathrm{phys}}=- 2\cdot 2+1\cdot 8-0\cdot 6=4\,,
\end{equation*}
which is the right number of the physical degrees of freedom. This also agrees with (\ref{NEM}) for $d=4$.

\end{example}

\begin{example}
As a final illustration of a homogeneous system, consider a massless scalar field governed by the d'Alembert equation $\square \Phi = 0$. The corresponding two-sided resolution reduces to the trivial complex $0 \to \PP(-2) \to \PP(0) \to 0$, which immediately yields $N = 2$. Alternatively, the d'Alembert equation can be recast as an equivalent first-order system:
\begin{equation*}
    \partial_\mu \Phi - \Psi_\mu = 0, \qquad \partial^\mu \Psi_\mu = 0.
\end{equation*}
The mass dimensions of the fields $\Psi_\mu$ and $\Phi$ naturally differ by one unit. Choosing the scalar field $\Phi$ dimensionless, the resulting graded resolution reads:
\begin{equation*}
    \xymatrix{0 \ar[r] & \PP(-1)^d \oplus \PP(-2) \ar[r] & \PP(-1)^d \oplus \PP(0) \ar[r] & 0}\,,
\end{equation*}
which implies
\begin{equation*}
     N_{\mathrm{phys}}=(1\cdot d+2\cdot 1)-(1\cdot d+0\cdot 1)=2  \,.
\end{equation*}
In this representation, the internal conformal weights (mass dimensions) of the fields explicitly contribute to the number of physical degrees of freedom---an effect that cannot be absorbed by a uniform shift in the module degree.
\end{example}

\subsection{Inhomogeneous systems }\label{IS}

To extend the above framework to inhomogeneous systems, the graded structure on $\PP$-modules must be relaxed to a {\em filtration}. The standard filtration $F$ on the polynomial ring $\PP$ is defined by the ascending chain of finite-dimensional $\mathbb{C}$-vector spaces $F_i\PP \subset F_{i+1}\PP$, where
\[
F_i\PP = \big\{f\in \PP \;\big|\; \deg f \leq i \big\} = \bigoplus_{k=0}^i \PP_k\,.
\]
By definition, $F_i\PP \cdot F_j\PP \subset F_{i+j}\PP$ and $\PP = \bigcup_{i\geq 0} F_i\PP$. Similarly, a filtration on a $\PP$-module $\MM$ is prescribed by an ascending sequence of finite-dimensional $\mathbb{C}$-vector spaces
\begin{equation}\label{FM}
0=F_{-N}\MM\subset\cdots \subset F_0\MM \subset F_1\MM \subset  \cdots \subset \MM
\end{equation}
compatible with the ring filtration, meaning that $F_i\PP \cdot F_j\MM \subset F_{i+j}\MM$, and satisfying the exhaustivity condition $\MM = \bigcup_{i\geq -N} F_i\MM$. To any filtration $F$ of a module $\MM$ one can associate the shifted filtration $F(\ell)$ such that $F(\ell)_i\MM=F_{i+\ell}\MM$. A filtration $F$ on $\MM$ is called {\em good} (or {\em admissible}) if $F_1\PP\cdot F_j\MM = F_{j+1}\MM$ for all sufficiently large $j$. Every finitely generated $\PP$-module is  known to admit a good filtration.

An essential feature of good filtrations is their compatibility with submodules and quotient modules. Specifically, given a filtered $\PP$-module $\MM$ equipped with a good filtration $F$, any submodule $\NN \subset \MM$ naturally inherits a good filtration defined by $F_i\NN = F_i\MM \cap \NN$ (Artin--Rees lemma \cite{Eisenbud}). Similarly, the quotient module $\MM/\NN$ inherits a good filtration given by $F_i(\MM/\NN)=(F_i\MM+\NN)/\NN \simeq  F_i\MM/F_i\NN$.

If $\MM=\bigoplus_{i\geq0}\MM_i$ is a graded module as above, then $F_i\MM=\MM_0\oplus\cdots \oplus \MM_i$ is a good filtration on $\MM$.
For a free module $\PP^k$, a natural way to define a grading is to assign some integer weights (or degrees) $u=(u_1,\dots,u_k)\in {\mathbb Z}^k $ to its generators. 
We denote the {resulting} graded module $\bigoplus_j\PP(-u_j)$ by $\PP^k\langle u\rangle$.
Then the induced good filtration is defined by
\begin{equation}\label{wfilt}
F_s\PP^k\langle u\rangle=\big\{f=(f_1,\dots,f_k)^T\;\big|\;\deg f_j+u_j\le s\ \ \forall j\big\}.
\end{equation}

{For a nonzero element $f\in\PP^k\langle u\rangle$, we write $|f|:=\max_j(\deg f_j+u_j)$ for its weighted degree (weighted order), and $|0|:=-\infty$, so that $F_s\PP^k\langle u\rangle=\{f\,|\,|f|\le s\}$. The leading form $\mathrm{lt}(f)$ of $f\neq0$ is the vector of the homogeneous components of the $f_j$ of degree $|f|-u_j$; it is a homogeneous element of degree $|f|$ in $\bigoplus_j\PP(-u_j)$.}

On the other hand,  to each filtered module (\ref{FM}), one can  associate the graded module
\begin{equation*}
    \gr_F \MM = \bigoplus_{i= -N}^\infty  F_i\MM / F_{i-1}\MM\qquad (F_{-N-1}:=0)\,.
\end{equation*}
Now, the Hilbert series of a filtered module $\MM$ is defined as the Hilbert series of its associated graded module, namely $H_\MM(z) := H_{\gr_F \MM}(z)$. According to the Hilbert--Serre Theorem, this series evaluates to a rational function of the form (\ref{delta}), thereby uniquely determining both the Krull dimension $\Delta = \dim \MM$ and the multiplicity $e(\MM) = P(1)$ of the original inhomogeneous module. Since any two good filtrations on $\MM$ are mutually bounded up to a constant shift in degree, the choice of filtration does not alter the asymptotic behavior of the dimensions, ensuring that these fundamental invariants  $\Delta$ and $e$ depend solely on the internal algebraic structure of $\MM$ and are entirely independent of the admissible filtration chosen. 

Our strategy is to compute the desired Hilbert series for the first extension module $\ext^1_\PP(\coker\, A, \PP)$ from a filtered two-sided resolution of the homomorphism $A^T$. Recall that a homomorphism $f:\MM\to\NN$ of two filtered modules is said to have degree $j$ if $f(F_i\MM)\subset F_{i+j}\NN$ holds for all $i$. Any such filtered homomorphism of degree $j$ naturally induces a homomorphism of graded modules $\gr_F f: \gr_F \MM \to \gr_F \NN$ of the same degree $j$, acting on each component as $\gr_F f ([x]) = [f(x)]$.\footnote{Consequently, the assignment $\MM \mapsto \gr_F \MM$ defines a functor from the category of filtered modules to the category of graded modules, where the morphisms are restricted to degree-zero homomorphisms.}

 A two-sided resolution
\begin{equation}\label{G2SR}
 \mathbf{F}:
 \xymatrix
{\cdots\ar[r]&  \FF^{r_{-1}} \ar[r]^{A_{-1}}& \FF^{r_{0}} \ar[r]^{A^T}& \FF^{r_{1}} \ar[r]^{A_1^T}& \FF^{r_2} \ar[r] & \cdots}
\end{equation}
of the homomorphism $A^T$ is said to be {\em filtered} if all free modules are equipped with good filtrations and all  maps are homomorphisms of degree zero. Importantly, any two-sided resolution can be turned into a filtered one.
Since the components of the maps are polynomials, one can always assign suitable shift degrees to the generators of each free module $\FF^{r_k}= \PP^{r_k}\langle u_k\rangle$, thereby making all the maps degree-zero homomorphisms with respect to these induced good filtrations.

In the general case, computing the cohomology of filtered complexes is a non-trivial task that requires invoking the cumbersome machinery of spectral sequences. This algebraic complication, however, can be  bypassed if the filtered resolution is chosen in an appropriate manner. Specifically, let us assume that all the homomorphisms in the complex (\ref{G2SR}) are {\em strict}. By definition, a homomorphism
$f: \MM \to \NN$ of filtered modules is called strict if $$f(F_i\MM) = f(\MM) \cap F_i\NN$$ for all $i$, meaning that the filtration on the image is exactly the one induced by $\NN$. Under this condition, the associated graded functor becomes {\em exact} on the category of these modules, which drastically simplifies the computation of cohomology. More precisely, we have the following theorem.

\begin{theorem}\label{T-allstrict}
Let $\mathbf{F}$ be a filtered complex of $\PP$-modules as in (\ref{G2SR}). If all the coboundary maps in $\mathbf{F}$ are strict homomorphisms with respect to the good filtrations, then the cohomology functor commutes with the associated graded functor. That is, for each $n$, there is a natural isomorphism of graded $\PP$-modules\footnote{This is equivalent to the statement that the spectral sequence associated with the filtered complex collapses at the $E_1$ page.}
\begin{equation}\label{commute}
    \gr_F H_n(\mathbf{F}) \cong H_n(\gr_F \mathbf{F})\,.
\end{equation}
\end{theorem}

Consequently, applying the Euler--Poincaré principle to the associated graded complex allows one to express the alternating sum of the Hilbert series of the inhomogeneous cohomology modules directly in terms of the components of $\gr_F\mathbf{F}$. Under the strictness assumption, this alternating sum evaluates identically to that of the original filtered modules:
\begin{equation}\label{FEPA}
    \sum_{n} (-1)^n H_{H_n(\mathbf{F})}(z) = \sum_{n} (-1)^n H_{\FF^{r_n}}(z)\,,
\end{equation}
where the Hilbert series of all inhomogeneous modules are understood as the Hilbert series of their corresponding associated graded modules. Then, the same dimensional argument for the higher extension modules $\ext^i_\PP(\coker A, \PP)$ for $i > 1$ ensures that they do not contribute to the dominant pole at $z = 1$. This allows one eventually to express the multiplicity $e\big(\ext^1_\PP(\coker A, \PP)\big)$ purely in terms of the Betti numbers---or the shift degrees---of the associated graded complex $\gr_F \mathbf{F}$ by the same formula (\ref{N1}).

Unfortunately, the assumption that the two-sided resolution (\ref{G2SR}) is strict—and, in particular, that the homomorphism \(A^T\) is strict—is overly restrictive and is frequently violated in physical applications. To bypass this algebraic complication, the original system of equations must be replaced by an equivalent \emph{strongly integrable} system. The precise algebraic machinery and the relevant definitions are introduced below.

\begin{definition}\label{D85} 
Two PDE systems are called equivalent if their modules of physical solutions are isomorphic. 
\end{definition}

Recall that a matrix \(A \in \PP^{n \times m}\) is called \emph{unimodular} if it admits either a left or right inverse matrix \(B\), such that
\begin{equation*} 
BA = 1_m \quad \text{or} \quad AB = 1_n\,. 
\end{equation*}
The first (resp. second) identity requires \(n \geq m\) (resp. \(m \geq n\)). Square unimodular matrices are invertible and form a multiplicative group.

Given a system of PDEs \(\hat{A}f=0\) with symbol \(A \in \PP^{m \times n}\), consider a new PDE system 
\begin{equation*} 
\hat{B}\varphi=0\,, 
\end{equation*}
whose symbol is \(B = PAQ\), where \(P \in \PP^{p \times m}\) and \(Q \in \PP^{n \times q}\) are unimodular matrices with \(p \geq m\) and \(q \geq n\). Although the modified PDE system may involve more fields and equations, its physical core remains identical to the original one, as demonstrated below.

\begin{proposition}\label{P-PAQ}
The PDE systems with symbols \(A\) and \(B\) are equivalent in the sense of Definition \ref{D85}. 
\end{proposition}
\begin{proof}
{Since $p\ge m$ and $q\ge n$, there are matrices $P'$ and $Q'$ such that $P'P=1_m$ and $QQ'=1_n$. Hence, $P^T$ is surjective and $Q'^TQ^T=1_n$, so that $\mathrm{im}\,B^T=Q^T(\mathrm{im}\,A^T)$ and $\PP^q=Q^T(\PP^n)\oplus\ker Q'^T$. Therefore, $\coker B^T\simeq\coker A^T\oplus\ker Q'^T$. The second summand is a direct summand of a free module, hence projective and torsion-free, and thus $\tor(\coker B^T)\simeq\tor(\coker A^T)$.}
\end{proof}

A matrix $A\in\PP^{m\times n}$ defines a filtered map {(i.e., a homomorphism of degree zero)} of two filtered free modules $\PP^n\langle u\rangle\to\PP^m\langle u'\rangle$ if and only if $\deg A_{ij}\le u_j-u'_i$ for all $i,j$. Then the associated map of graded modules $\gr A$ corresponds to the homogeneous \emph{leading matrix} $\mathrm{lt}(A)$, whose $(i,j)$ entry is the component of $A_{ij}$ of degree exactly $u_j-u'_i$. 
Note that  the transpose matrix  $A^T$ defines a filtered map of free modules with the opposite weights $\PP^m\langle -u'\rangle\to\PP^n\langle -u\rangle$ 
 under the same inequalities, and $\mathrm{lt}(A^T)=\mathrm{lt}(A)^T$.

\begin{definition}
\label{def:formally_integrable}
A PDE system \(\hat{A}f=0\) is called \emph{integrable} if the corresponding homomorphism \(A^T: {\PP^m\langle u\rangle\to\PP^n\langle u'\rangle} \) is filtered and strict for some weights $u,u'$, and \emph{strongly integrable} if the transpose homomorphism \(A: {\PP^n\langle -u'\rangle\to\PP^m\langle -u\rangle} \) is also strict.\footnote{In \cite{LP}, a strongly integrable system was called {\em doubly weakly involutive}.}
\end{definition}

From the geometric theory of PDEs, the algebraic property of integrability introduced above translates directly into the classical concept of \emph{formal integrability} \cite{Seiler}. Algebraically, the strictness of the filtered homomorphism \(A^T\) guarantees that any differential consequence of order \(r\) can be derived directly from the initial equations by differentiation of order at most \(r-{\kappa_i}\) {applied to the \(i\)-th equation}, without the appearance of hidden, lower-order equations due to cancellations in the leading symbols.

It is crucial to emphasize that formal integrability is a structurally \emph{weaker} property than \emph{involutivity} \cite{Seiler}. Although every involutive system is formally integrable, the converse is not generally true. For instance, the system \(u_{xx} = u_{yy} = 0\) is formally integrable (as is any homogeneous system) but is not involutive \cite[Example~7.2.2]{Seiler}. Furthermore, while achieving full involutivity requires a more rigid organization of the leading symbol and typically relies on the machinery of Gr\"{o}bner (or Janet/involutive) bases, the verification and analysis of formal integrability can be fully achieved using the less restrictive framework of Macaulay's \(H\)-bases \cite{Sauer2001}.

In {\cite[Conj.~4.15]{LP}}, it was conjectured that every PDE system is equivalent to a strongly integrable one. A constructive proof of this statement is presented in Appendix \ref{PrSI}.  There, it is shown that an equivalent strongly integrable system can always be obtained via an appropriate unimodular transformation, as described above.

Once the system has been brought into a strongly integrable form, with matrix \(A\), we can define the associated graded homomorphism
\[
    \gr A:\GG^n\longrightarrow\GG^m 
\]
with matrix $\mathrm{lt}(A)$.  Proceeding as in Section \ref{HS}, we construct graded free resolutions
of the associated graded modules \(\coker(\gr A)\) and
\(\coker(\gr A^T)\). Splicing these resolutions together, we obtain a
graded two-sided resolution of the homogeneous system \(\gr A\):
\begin{equation}\label{G2SRh}
 \mathbf{G}:
 \xymatrix
{\cdots\ar[r]&  \GG^{r_{-1}} \ar[r]& \GG^{r_{0}}
 \ar[r]^{\gr A^T}& \GG^{r_{1}}
 \ar[r]& \GG^{r_2} \ar[r] & \cdots}\,,
\end{equation}
where \(\GG^{r_k}=\bigoplus_j\PP(-\ell_{k,j})\) are graded free
modules and all differentials are homogeneous homomorphisms of
degree zero.

Since $A$ and $A^T$ are strict, we have $\gr(\coker A)=\coker\,\mathrm{lt}(A)$ and $\gr(\coker A^T)=\coker\,\mathrm{lt}(A)^T$ by Lemma~\ref{L-crit}. Therefore, by Robbiano's Homological Lifting Theorem \cite[Thm.~1.8]{RossiSharifan2009},\footnote{The proof in {\em Op.cit.} does not use the locality assumption.} the graded free resolutions entering this construction can be lifted to filtered free resolutions of $\coker A$ and $\coker A^T$ that begin with $A$ and $A^T$, respectively, and whose differentials are all strict. Splicing the resolution of $\coker A^T$ with the dual of the resolution of $\coker A$ along $A^T$, we obtain a filtered two-sided resolution $\mathbf F$ of $A^T$ whose associated graded complex is precisely $\mathbf G$,
\[
    \mathbf{G}=\gr_F\mathbf{F}\,,
\]
because $\mathrm{lt}(B^T)=\mathrm{lt}(B)^T$ for dual weights. Note, however, that the homomorphisms $A_1^T,A_2^T,\ldots$ of $\mathbf F$ are transposes of strict homomorphisms, and the transpose of a strict homomorphism need not be strict. Therefore, Theorem~\ref{T-allstrict} does not apply to $\mathbf F$, and, in general, $\gr_F H(\mathbf F)\not\simeq H(\mathbf G)$. Fortunately, the discrepancy is concentrated in modules of dimension at most $d-2$, and it does not affect the multiplicity of the module of physical solutions.

\begin{theorem}\label{T-DoF}
Let the system $\hat Af=0$ be strongly integrable with respect to the weights $(\theta,\kappa)$, and let $\mathbf G$ be a graded two-sided resolution (\ref{G2SRh}) of the homogeneous homomorphism $\mathrm{lt}(A)^T$, with the Betti numbers $\beta_{ji}$ defined by (\ref{Fr}). Then the number of physical degrees of freedom is given by
\begin{equation}\label{N2}
e\big(\tor(\coker A^T)\big)=\sum_{i,j}(-1)^i\,j\,\beta_{ji}\,.
\end{equation}
\end{theorem}
The proof is given in Appendix~\ref{PrSI}. Thus, formula (\ref{N1}) applies to any system once it has been brought into a strongly integrable form.

\begin{example} 
Proceeding with Example~\ref{Ex73}, let us consider the Proca equation for a massive vector field:
\begin{equation}\label{PrEq}
P_\mu := M_\mu(A) + m^2 A_\mu = 0\,,
\end{equation}
where \(M_\mu(A) := \square A_\mu - \partial_\mu \partial^\nu A_\nu\) denotes the Maxwell operator. The mass term makes the differential operator
non-homogeneous with respect to the differential order. We assign a zero weight to the field \(A_\mu\), so that the equations \(P_\mu\) acquire a weight of two. 
Taking the divergence of (\ref{PrEq}), we obtain the non-trivial differential consequence 
\begin{equation}\label{TC}
\partial^\mu P_\mu = {m^2} \partial^\mu A_\mu=0\,.
\end{equation}
This differential constraint has a weight of one but arises from a differential combination of weight three, which implies that the Proca system is not integrable. Completing the system (\ref{PrEq}) with the transversality condition \(T := \partial^\mu A_\mu = 0\), we obtain an equivalent system of PDEs whose symbol \(B \in \PP^{(d+1)\times d}\) consists of the square matrix $(p^2+m^2)\eta_{\mu\nu}-p_\mu p_\nu$ augmented with the row $p_\mu$. It is straightforward to see that the completed system is strongly integrable. Passing to the principal symbols yields the associated homogeneous system
\begin{equation*}
M_\mu(A) := \square A_\mu - \partial_\mu \partial^\nu A_\nu = 0\,, \qquad T := \partial^\mu A_\mu = 0\,,
\end{equation*}
which satisfies a single Noether identity, \(\partial^\mu M_\mu = 0\), of weight three. The two-sided graded resolution takes the form:
\begin{equation*}
    \xymatrix{0 \ar[r] &\PP(-3)\ar[r] &\PP(-2)^d \oplus \PP(-1) \ar[r] &  \PP(0)^d \ar[r] & 0}\,.
\end{equation*}
By {Theorem~\ref{T-DoF}}, the number of physical degrees of freedom is
\begin{equation*}
    N_{\mathrm{phys}}=-0+(2d+1)-3=2(d-1)\,.
\end{equation*}
This is twice the number of propagating polarizations,
as expected for the phase-space degrees of freedom
of a massive vector field, cf. Example \ref{Ex73}.

\end{example}

\begin{example}\label{Ex-FP} 
Restricting to \(d=4\), let us consider the Fierz--Pauli equations for a free massive spin-two field:
\begin{equation}\label{FPeq}
E_{\mu\nu} := \mathcal{E}_{\mu\nu}(h) + m^2(h_{\mu\nu} - \eta_{\mu\nu}h) = 0\,,
\end{equation}
where \(h = \eta^{\mu\nu}h_{\mu\nu}\), \(\mathcal{E}_{\mu\nu} = -2G^L_{\mu\nu}\), and \(G^L_{\mu\nu}\) is the linearized Einstein operator (see Example~\ref{Ex74}). The system is Lagrangian and possesses neither gauge symmetries nor Noether identities. As a consequence, the matrix symbol \(A(p) \in \PP^{10\times10}\) is symmetric (\(A^T = A\)) and nondegenerate, with
\begin{equation*}
\Delta_0 = \det A = -3m^{10}(p^2 + m^2)^5\,.
\end{equation*}
By Theorem~\ref{Th3}, this implies ten physical degrees of freedom, which correspond to five propagating polarizations for the massive spin-two field.

We assign a zero weight to the field \(h_{\mu\nu}\), so that the equations \(E_{\mu\nu}\) receive a weight of two. The principal symbol of (\ref{FPeq}) is then given by the homogeneous operator \(\mathcal{E}_{\mu\nu}\). The kernel of this operator is spanned by the linearized diffeomorphisms {$\delta h_{\mu\nu}=\partial_\mu\xi_\nu+\partial_\nu\xi_\mu$; dually, $\partial^\mu\mathcal{E}_{\mu\nu}\equiv 0$}. On the other hand, \(\ker A = 0\), which implies that the system is not integrable: since $\ker\mathrm{lt}(A)\neq0=\gr(\ker A)$, the map $A$ is not strict by Lemma~\ref{L-crit}, and neither is $A^T=A$. Specifically, there exist the following hidden consequences:
\begin{equation}\label{FPhidden}
\partial^\mu E_{\mu\nu} = m^2C_\nu\,, \quad C_\nu := \partial^\mu h_{\mu\nu} - \partial_\nu h\,; \qquad
\eta^{\mu\nu}E_{\mu\nu} - 2\partial^\nu C_\nu = -3m^2h \,.
\end{equation}
The four constraints \(C_\nu = 0\) have differential order $1$ but arise from a differential combination of order $3$. The last relation yields an algebraic constraint, \(h = 0\), of order $0$. Supplementing the equations (\ref{FPeq}) with their differential consequences (\ref{FPhidden}) yields the equivalent system:
\begin{equation}\label{FPcompl}
E_{\mu\nu}(h) = 0\,, \qquad C_\mu(h) = 0\,, \qquad h = 0\,.
\end{equation}
The new equations \(C_\mu = 0\) and \(h = 0\) are assigned weights of one and zero, respectively. Computations performed in \texttt{Macaulay2} show that the completed system (\ref{FPcompl}) is already strongly integrable. The associated homogeneous system consists of the equations
\begin{equation*}
{\mathcal{E}_{\mu\nu}}(h) = 0\,, \qquad C_\mu(h) = 0\,, \qquad h = 0\,.
\end{equation*}
Relations (\ref{FPhidden}) give rise to {two independent sets of} Noether identities:
\begin{equation*}
\partial^\mu\mathcal{E}_{\mu\nu} = 0\,, \qquad \eta^{\mu\nu}\mathcal{E}_{\mu\nu} - 2\partial^\mu C_\mu = 0\,,
\end{equation*}
where the first is of degree $3$ and the second is of degree $2$. The graded two-sided resolution is therefore given by
\begin{equation*}
0 \to \PP(-3)^4 \oplus \PP(-2) \to \PP(-2)^{10} \oplus \PP(-1)^4 \oplus \PP(0) \to \PP(0)^{10} \to 0\,,
\end{equation*}
and {Theorem~\ref{T-DoF}} yields
\begin{equation*}
N_{\mathrm{phys}} = -0 + (20 + 4 + 0) - (12 + 2) = 2 \cdot 5\,,
\end{equation*}
confirming five physical polarizations.
\end{example}

\subsection{Relation to the Einsteinian strength of PDEs}
The origins of covariant algebraic counting of physical degrees of freedom in field theory trace back to Einstein's seminal work~\cite{Einstein1956}. He introduced the concept of the \emph{strength} of a system of differential equations as a measure of how tightly the equations constrain their solution space: the stronger the equations, the fewer degrees of freedom the system possesses. The underlying idea is to expand solutions in formal power series around a generic point and evaluate the asymptotic growth of the number of independent Taylor coefficients that remain after imposing the field equations and factoring out gauge transformations. Further discussions of Einsteinian strength, including its relation to Cartan's characters, can be found in~\cite{Seiler, KLS1}.

To make this construction precise, consider a linear system of $m$ partial differential equations for $n$ field components $f=(f_1,\dots,f_n)^T$ on a $d$-dimensional domain $\Omega$:
\begin{equation*}
(\hat A f)_i = \sum_{j=1}^n A_{ij}(\partial)f_j=0\,,
\qquad i=1,\ldots,m.
\end{equation*}
We seek formal solutions in the space
\begin{equation*}
\mathcal F=\mathbb C[[x^1,\dots,x^d]]\,,
\end{equation*}
where the coordinates are understood to be {centered} at a generic point of $\Omega$. Let $\mathcal S=\ker_{\mathcal F^n}\hat A$ denote the space of formal solutions to the system. In the presence of gauge symmetries, we define the subspace of trivial (pure gauge) solutions by
\begin{equation*}
\mathcal S_{\mathrm{triv}}
=
\operatorname{span}_{\mathbb C}
\left\{
\hat Rg
\;\middle|\;
\hat R\in\mathcal D^{n\times l},
\hat A\hat R=0,
g\in\mathcal F^l,
l\geq 1
\right\}\,.
\end{equation*}
 Thus, the space of physically inequivalent formal solutions is identified with the quotient $
\mathcal S/\mathcal S_{\mathrm{triv}}$.
This module is Malgrange dual to 
$\mathcal N =\mathrm{tors}(\mathrm{coker}\,A^T)$:
$$\mathcal S/\mathcal S_{\mathrm{triv}}\;\simeq\;\mathrm{Hom}_P(\mathcal N,\mathcal F).$$

To count the independent Taylor coefficients, let $p_N$ denote the projection onto Taylor polynomials of total degree at most $N$:
\begin{equation*}
p_N(f)=
\sum_{|\alpha|\leq N}
\frac{\partial^\alpha f(0)}{\alpha!}x^\alpha.
\end{equation*}
The corresponding Hilbert function
\begin{equation*}
h_{\mathcal S}(N)
=
\dim p_N(\mathcal S)-\dim p_{N-1}(\mathcal S)
\end{equation*}
counts the number of new independent Taylor coefficients of degree $N$ allowed by the field equations. Similarly,
\begin{equation*}
h_{\mathcal S_{\mathrm{triv}}}(N)
=
\dim p_N(\mathcal S_{\mathrm{triv}})
-
\dim p_{N-1}(\mathcal S_{\mathrm{triv}})
\end{equation*}
counts the corresponding coefficients associated with trivial solutions. The number of physically inequivalent coefficients of degree $N$ is therefore
\begin{equation*}
h_{\mathrm{phys}}(N)
=
h_{\mathcal S}(N)-h_{\mathcal S_{\mathrm{triv}}}(N).
\end{equation*}

By the Malgrange duality, the Hilbert function $h_{\mathrm{phys}}(N)$ is equal to the Hilbert function $h_{\mathcal N}(N) = \dim (F_N {\mathcal N}/ F_{N-1} {\mathcal N})$ of the module $\mathcal N$, where the filtration on $\mathcal N$ is induced from the one on $\PP^n$. 
By a standard asymptotic formula~\cite[Ex.~12.6]{Eisenbud}, 
$$
h_{\mathcal N}(N) = e(\mathcal N,d-1)\,\frac{N^{d-2}}{(d-2)!}+O(N^{d-3}).
$$
Using the asymptotic  equality $\binom{N+d-1}{N}\sim N^{d-1}/(d-1)!$ and (\ref{eq:Nphys=e}), we obtain the Einstein's definition of the number of physical degrees of freedom per spacetime point:
\begin{equation}
\label{EinsteinDoF}
N_{\mathrm{phys}}
=
\frac{1}{d-1}
\lim_{N\to\infty}
\frac{N\,h_{\mathrm{phys}}(N)}
{\binom{N+d-1}{N}}.
\end{equation}
Einstein's {\em coefficient of freedom}~\cite{Einstein1956} is then equal to $(d-1)N_{\mathrm{phys}}$. 

Note that for a system without gauge symmetries (if $\ker A=0$), we have $\mathcal S_{\mathrm{triv}}=0$ and $\NN=\MM=\coker A^T$ by Proposition~\ref{P41}. Hence, in this case the formula~(\ref{eq:Nphys=e}) gives the equality
$
 N_{\mathrm{phys}}=e(\coker A^T).
 $
This value is equal to
the leading coefficient of  Kolchin's {\em differential dimension polynomial} of the system~\cite{Kolchin}. This connection with Einstein's definition has been first established  by Mikhalev and Pankratiev~\cite{MP1980}; see also the monograph~\cite{KLMP}. 


In \cite{KLS1}, a method was proposed for computing this number from a two-sided resolution
\begin{equation}\label{G2SRdual}
\mathbf F^\ast:
\quad
\xymatrix{
\cdots\ar[r]&
\FF^{r_2}\ar[r]^{{\hat A_{1}}}&
\FF^{r_1}\ar[r]^{\hat A}&
\FF^{r_0}\ar[r]^{{\hat A_{-1}^{T}}}&
\FF^{r_{-1}}\ar[r]&\cdots
}
\end{equation}
of the differential operator $\hat A$, provided that the corresponding system $\hat A f=0$ is involutive. By construction, $\mathbf F^\ast$ is the $\mathbb C$-linear dual complex of the complex $\mathbf F$ formed by the symbols of the differential operators in the two-sided resolution \eqref{G2SR}. More precisely,
\[
\mathbf F^\ast=\operatorname{Hom}_{\mathbb C}(\mathbf F,\mathbb C),
\qquad
\FF=\PP^\ast=\mathbb C[[x^1,\ldots,x^d]].
\]
The two-sided resolution \eqref{G2SRdual} is obtained by splicing together the standard compatibility complexes for the differential operators $\hat A$ and $\hat A^\dagger$.

The relation between the complexes $\mathbf{F}$ and $\mathbf{F}^\ast$ relies on the exactness of algebraic dualization over $\mathbb C$. In particular, the dualization preserves the standard monomial-degree grading and induces an isomorphism    $H^n(\mathbf{F}^\ast)\simeq H_n(\mathbf{F})^\ast $  between the corresponding cohomology spaces. Since the homogeneous components are finite-dimensional, their dimensions coincide with those of their duals. Consequently, the two complexes have identical alternating Hilbert series and can be used interchangeably to compute the relevant graded dimensions. {For strongly integrable systems}, this yields the same number of physical degrees of freedom from either two-sided resolution.
After appropriate identifications, relation \eqref{N1} for the number of physical degrees of freedom reproduces Eq.~(80) of \cite{KLS1} precisely.

\section*{Acknowledgments}
This research was funded by the Ministry of Science and Higher Education of the Russian Federation under the research project FSWM-2025-0007. The research described in Section~8 concerning the connection between the Einsteinian degree of freedom and Betti numbers was carried out with the support of RSF grant No.~24-21-00341 (\url{https://rscf.ru/project/24-21-00341/}). During the preparation of this work, various models of ChatGPT and Claude were used to assist with text editing and testing ideas. The authors take full responsibility for the content of the manuscript.

\section*{Data Availability Statement}
Data sharing is not applicable to this article as no new data were created or analyzed in this study.

\appendix

\section{Length and multiplicity}
\label{AppB}

In this section, we outline the key algebraic components and the algorithmic procedure for evaluating the multiplicity of a torsion module via formula \eqref{e}.

The computation proceeds as follows. Given the module of physical solutions $\NN = \tor(\MM)$, we first compute its annihilator $\mathrm{Ann}_{\PP}(\NN)$ and support $\mathrm{supp}(\NN)$. The latter, being an affine algebraic variety in $\mathbb{C}^d$, decomposes into irreducible components:
\begin{equation}\label{VVV}
    \mathrm{supp}(\NN) = V_1 \cup V_2 \cup \cdots \cup V_s\,.
\end{equation}
We then isolate the irreducible components of codimension one. The number of such components determines the number of summands $r$ in \eqref{e}. As an algebraic variety, each codimension-one irreducible component is defined by the zero locus of a unique (up to a multiplicative constant) irreducible polynomial $g \in \PP$, the degree of which directly enters formula \eqref{e}. The remaining steps involve localizing the module $\NN$ at each principal prime ideal $\langle g \rangle$ and evaluating the length of the resulting localized module $\NN_{\langle g \rangle}$.

\paragraph{Localization over a principal prime ideal.} 
To localize the ring $\PP$ at the principal prime ideal $\langle g \rangle$ means to construct a new ring, denoted by $\PP_{\langle g \rangle}$, by formally inverting every element of $\PP$ that does not belong to $\langle g \rangle$:
$$
\PP_{\langle g \rangle} = \left\{ \frac{r}{s} \ \middle|\ r, s \in \PP,\ s \notin \langle g\rangle \right\}\,.
$$
This construction generalizes the standard transition from a polynomial ring $\PP$ to its field of fractions (the field of rational functions $\QQ$). In this context, constructing the full field of fractions corresponds to localizing at the zero prime ideal $\langle 0 \rangle$, where every nonzero element is inverted. 
In contrast, localizing at $\langle g \rangle$ forces only the polynomials coprime to $g$ to become invertible units, while keeping $g$ itself non-invertible. As a result, the localized ring $\PP_{\langle g \rangle}$ becomes a discrete valuation ring (DVR). It possesses a unique maximal ideal $\mathfrak{m} =  g  \PP_{\langle g \rangle}$ generated by the same irreducible polynomial $g$.

This algebraic modification of the base ring naturally induces the localization of any $\PP$-module $\NN$. Formally, this can be defined via the tensor product as an extension of scalars:
\begin{equation*}
    \NN_{\langle g \rangle} =  \PP_{\langle g \rangle}\otimes_{\PP}\NN  \,.
\end{equation*}
Concretely, this tensor construction means that elements of $\NN_{\langle g \rangle}$ can be represented as formal fractions $n/s$, where $n \in \NN$ and $s \in \PP \setminus \langle g\rangle$. 

A remarkable computational advantage of this localization is that the localized ring $\PP_{\langle g \rangle}$ is a principal ideal domain (specifically, a DVR). Consequently, any finitely generated module over $\PP_{\langle g \rangle}$ becomes structurally transparent. From a practical standpoint, this means that any relation or symbol matrix representing the module can be brought into its canonical Smith normal form. This reduction can be achieved entirely through standard elementary row and column operations over $\PP_{\langle g \rangle}$, drastically simplifying explicit calculations.

\paragraph{The length of a module.}  
In commutative algebra, the {\em length of a module} serves as a natural generalization of the dimension of a vector space. While the dimension counts the number of basis elements over a field, the length measures the size and internal complexity of a module.

Let $\mathcal R$ be a ring and let $\MM$ be an $\mathcal R$-module. The {\em length} of $\MM$, denoted by $\ell_{\mathcal R}(\MM)$, is defined as the supremum of the lengths $n$ of all strictly increasing chains of submodules:
\begin{equation*}
    0 = \MM_0 \subset \MM_1 \subset \MM_2 \subset \dots \subset \MM_n = \MM\,.
\end{equation*}
If a maximal (i.e., unrefinable) chain of finite length exists, the Jordan--H\"older Theorem guarantees that every maximal chain has the same length $n$. 

In general, a finitely generated module $\NN$ over a polynomial ring $\PP$ possesses infinite length whenever its support has positive Krull dimension. However, let $g \in \PP$ be an irreducible polynomial associated with an irreducible component of $\mathrm{supp}(\NN)$ of codimension one, as discussed above. Then we can study the module $\NN$ locally by localizing the polynomial ring at the principal prime ideal $\langle g\rangle$. This yields the localized module $\NN_{\langle g\rangle}$, which is a torsion module over the DVR $\PP_{\langle g \rangle}$. Because $\PP_{\langle g \rangle }$ is a principal ideal domain (PID), the classical structure theorem for finitely generated modules applies unconditionally. Every such localized torsion module $\NN_{\langle g \rangle}$ decomposes uniquely into a finite direct sum of cyclic modules of varying orders:
\begin{equation}\label{dsd}
    \NN_{\langle g\rangle } \simeq \bigoplus_{j=1}^m \PP_{\langle g\rangle} / \langle g^{s_j}\rangle\,,
\end{equation}
where each $s_j$ represents the algebraic order of the corresponding cyclic component. Since the length is additive with respect to direct sums, the computation of the module's length reduces to the sum of the lengths of its cyclic summands. The length of each cyclic block $\NN_j=\PP_{\langle g\rangle }/\langle g^{s_j}\rangle $ is exactly $s_j$, for which the maximal chain of submodules is given by
\begin{equation*}
    0 \subset  g^{s_j-1}  \NN_j \subset g^{s_j-2}  \NN_j \subset \cdots \subset  g \NN_j \subset \NN_j\,.
\end{equation*}
Therefore, the total length of the module $\NN_{\langle g\rangle }$ is simply computed as
\begin{equation}
\label{eq:len_is_sum_sj}
    \ell_{\PP_{\langle g\rangle }}(\NN_{\langle g\rangle}) = \sum_{j=1}^m s_j < \infty\,.
\end{equation}

From a practical viewpoint, for any finitely presented module, the explicit decomposition of the localized module into the direct sum \eqref{dsd} is  achieved straightforwardly by reducing its presentation matrix to the Smith normal form. Under this reduction, the non-trivial diagonal entries of the matrix provide exactly the powers $g^{s_j}$ that dictate the orders of the cyclic summands, making the computation of each $s_j$ completely constructive.

\begin{example}
    To illustrate the concepts introduced above, let us consider the fourth-order differential equation:
    \begin{equation*}
        (\square  +m_1^2)( \square  +m_2^2) \Phi=0\,.
    \end{equation*}
In physical terms, this equation describes a pair of relativistic scalar particles with distinct masses $m_1$ and $m_2$. Consequently, we expect four physical degrees of freedom (independent Cauchy data) per spatial point. Let us evaluate this counting algebraically.

The symbol matrix of the equation reduces to the scalar polynomial $A=g_1g_2$, where {$g_1=p^2+m_1^2$} and {$g_2=p^2+m_2^2$}. The module of physical solutions is thus $\NN=\PP/\langle g_1g_2\rangle$, yielding the annihilator $\mathrm{Ann}_\PP(\NN)=\langle g_1g_2\rangle$. When $m_1\neq m_2$, the characteristic variety decomposes 
into two distinct mass hyperboloids:
    \begin{equation*}
        \mathrm{supp}(\NN)=V_1\cup V_2\,,
    \end{equation*}
defined by $g_1=0$ and $g_2=0$, respectively. To  evaluate the length along the first mass-shell $V_1$, we localize the system at the prime ideal $\langle g_1 \rangle$. In the local ring $\PP_{\langle g_1 \rangle}$, the second factor $g_2$ is coprime to $g_1$ and thus becomes an invertible unit that can be factored out. This collapses the localized module to a simple cyclic factor:\footnote{The localization functor $\PP_{\langle g_1\rangle}\otimes_\PP-$, being exact, transforms exact sequences into exact ones. Applying it to the short exact sequence $0\to\langle g_1g_2\rangle\to\PP\to\PP/\langle g_1g_2\rangle \to 0$  immediately  yields  (\ref{loc}).}
\begin{equation}\label{loc}
    \NN_{\langle g_1 \rangle} \simeq \PP_{\langle g_1 \rangle} / \langle g_1 \rangle\,,
\end{equation}
which has length  one. By symmetry, localizing at the second prime ideal $\langle g_2 \rangle$ yields an isomorphic module, also of length one. Substituting these weights into the multiplicity formula (\ref{e}) and summing the independent geometric contributions, we obtain the expected number of physical degrees of freedom:
\begin{equation*}
    e(\NN) = 1 \cdot 2 + 1 \cdot 2 = 4\,.
\end{equation*}

In the limit $m_1=m_2=m$, the system reduces to the squared Klein--Gordon equation $(\square +m^2)^2 \Phi = 0$, with the annihilator becoming
$\mathrm{Ann}_\PP(\NN)=\langle g^2\rangle$ for {$g = p^2+m^2$}. The characteristic variety now comprises a single  irreducible mass hyperboloid $g = 0$ of degree $\deg g = 2$. Localizing the system at the principal prime ideal $\langle g \rangle$  encounters no coprime factors, leaving the quadratic power of the field equation intact within the localized ideal:
\begin{equation*}
    \NN_{\langle g \rangle} \simeq \PP_{\langle g \rangle} / \langle g^2 \rangle\,.
\end{equation*}
Therefore, $\ell_{\PP_{\langle g \rangle}}(\NN_{\langle g \rangle}) = 2$. Substituting these values into formula (\ref{e}) yields
\begin{equation*}
    e(\NN)  = 2 \cdot 2 = 4\,.
\end{equation*}
Thus, both scenarios consistently yield $e(\NN)=4$.  
\end{example}

\begin{example}\label{EB2}
As a less trivial example consider the equations of a free electromagnetic field. In Example \ref{Ex63}, we found that the annihilator of the module of physical solutions is the principal ideal $\mathrm{Ann}_\PP(\NN)=\langle p^2\rangle$. For $d>2$, this ideal is prime and defines the standard light-cone in $\mathbb{C}^d$. Consequently, the support $\mathrm{supp}(\NN)$ is an irreducible algebraic variety of codimension one, meaning that the multiplicity formula (\ref{e}) collapses to a single term ($r=1$) with $\deg p^2=2$. The corresponding weight is determined by the length of the localized module $\NN_{\langle p^2\rangle}$. Because the local ring $\PP_{\langle p^2\rangle}$ is a DVR, this length can be computed by bringing the symbol matrix,
\begin{equation*}
    A_{\mu\nu} = p^2\eta_{\mu\nu} - p_\mu p_\nu\,,
\end{equation*}
into its Smith  normal form via elementary row and column transformations over $\PP_{\langle p^2\rangle}$. Before performing this calculation, we note that  the matrix $A$ has generic rank $d-1$, with its kernel spanned by the vector $A_1=(p^\mu)$, satisfying $AA_1=0$. However, at each point on the light-cone $p^2=0$  except for the origin,  the rank of $A$ drops sharply to one. 

The entry $A_{11}=p^2-(p_1)^2$ is an invertible element in $\PP_{\langle p^2\rangle}$ and serves as our first pivot. For our choice of signature,  $A_{11}=-\mathbf{p}^2$, where $\mathbf{p}^2 = (p_2)^2 + \cdots + (p_d)^2$. We clear the first column by subtracting the first row multiplied by $ \alpha_i = p_i p_1/\mathbf{p}^2 $ from the $i$-th row for each $i > 1$. Since $A_{1j} = -p_1 p_j$ for $j > 1$, the updated entries in the lower-right $(d-1) \times (d-1)$ submatrix become
\begin{equation*}
    A'_{ij} = A_{ij} - \alpha_i A_{1j}  = p^2 \left( -\delta_{ij} +\frac{p_i p_j}{\mathbf{p}^2} \right)\,.
\end{equation*}
Applying a symmetric column operation to clear the first row yields the block-diagonal structure
\begin{equation*}
    A' = PAQ = \begin{pmatrix} -\mathbf{p}^2  & 0 \\ 0 & p^2 B \end{pmatrix} \,,
\end{equation*}
where $P$ and $Q$ are invertible matrices over $\PP_{\langle p^2\rangle}$, and $B$ is the $(d-1) \times (d-1)$ matrix with entries ${B}_{ij} = -\delta_{ij} + {p_i p_j}/{\mathbf{p}^2}$. Because $\mathbf{p}^2$ is invertible in $\PP_{\langle p^2\rangle}$, the matrix $B$ has rank $d-2$ and its nonzero eigenvalues are units in the local ring. Normalizing these invertible elements to $1$ allows us to bring $A$ into its Smith normal form:
\begin{equation*}
    \mathrm{SNF}(A)=\mathrm{diag} (1, p^2,\ldots, p^2, 0)\,.
\end{equation*}
This algebraic reduction is accompanied by a corresponding transformation of the kernel vector $A_1=(p^\mu)$, which is brought into the form $\mathrm{SNF}(A_1)=(0,\ldots,0, 1)^T$.

By definition, $\NN_{\langle p^2\rangle}=\mathrm{ker}(A^T_1)/\mathrm{im}(A^T)$, where 
$$A^T: \PP^d_{\langle p^2\rangle}\to\PP^d_{\langle p^2\rangle} \,,\qquad  A_ 1^T : \PP_{\langle p^2\rangle}^d\to \PP_{\langle p^2\rangle}\,.$$ 
Using the Smith normal form, we readily conclude that $\mathrm{ker}(A_1^T)\simeq\PP^{d-1}_{\langle p^2\rangle}$ and
$$
\NN_{\langle p^2\rangle}=\PP_{\langle p^2\rangle} /\langle 1\rangle\oplus \PP_{\langle p^2\rangle}/\langle p^2\rangle\oplus \cdots\oplus \PP_{\langle p^2\rangle}/\langle p^2\rangle= \underbrace{\PP_{\langle p^2\rangle}/\langle p^2\rangle\oplus \cdots\oplus \PP_{\langle p^2\rangle}/\langle p^2\rangle}_{d-2}\,.
$$
Hence, $\ell_{\PP_{\langle p^2\rangle}}(\NN_{\langle p^2\rangle})=d-2$, which yields  the  multiplicity $e(  \NN )=2(d-2)$. 
This perfectly agrees with the number of physical degrees of freedom of the electromagnetic field in $d$ dimensions. In so doing, the length of the solution 
module  $\ell_{\PP_{\langle p^2\rangle}}(\NN_{\langle p^2\rangle})$ precisely counts the number of transverse physical polarizations of a photon.  

\end{example}

\section{The proof of Theorem \ref{Th3}}\label{proof}

The proof relies on the following Fox--Milnor lemma, which reduces the consideration to the case of vanishing rank. 
\begin{lem} \label{lem:FM}
Let $\NN$ be the torsion submodule of a finitely generated module $\MM$ of rank $r$. Then
$$
\langle \Delta_k (\MM)\rangle =\left\{\begin{array}{cc}
     0\,, & \mbox{for}\; \;k<r\,; \\[2mm]
     \langle \Delta_{k-r}(\NN)\rangle\,,&  \mbox{for}\;\; k\geq r\,.
\end{array}\right.
$$
\end{lem}
For the proof, see~\cite[Lemma 4.10]{Blan}. 

An essential feature of Fitting ideals is their good behavior under localization. Let $\mathfrak{p} \subset \PP$ be a prime ideal, and let $\MM_\mathfrak{p}=\MM\otimes_\PP\PP_\mathfrak{p}$ denote the localization of the module $\MM$ at $\mathfrak{p}$. Since the operation of forming Fitting ideals commutes with localization, we have the equality
\begin{equation*}     
\mathrm{Fitt}_k(\MM_\mathfrak{p}) = \mathrm{Fitt}_k(\MM) \otimes_\PP \PP_\mathfrak{p}=  \mathrm{Fitt}_k(\MM)_{\mathfrak{p}}\,. 
\end{equation*}
This local property extends directly to the principal ideals generated by the determinant divisors: 
\begin{equation}\label{dp}
\langle \Delta_k(\MM_\mathfrak{p}) \rangle = \langle \Delta_k(\MM) \rangle \otimes_\PP \PP_\mathfrak{p}= \langle \Delta_k(\MM) \rangle_{\mathfrak{p}} \,.
\end{equation}
Now we are ready to give the proof of Theorem~\ref{Th3}. 

Consider the torsion module $\NN$. As any finitely generated module over $\PP$, it admits a presentation $\PP^p\stackrel{B}{\to}\PP^q\to\NN\to 0$ for some matrix {$B\in \PP^{q\times p}$} such that $\NN=\coker B$.\footnote{For a square matrix $B$, the proof can be found in \cite[Ch VII, \S~4.6]{Bourbaki}.} Then $\mathrm{Fitt}_0(\NN)\neq 0$ and the polynomial $\Delta_0(\NN)$ is the greatest common divisor of all $q\times q$ minors of the matrix $B$. 

Consider the decomposition (\ref{VVV}) of the support of $\NN$ into irreducible algebraic varieties, and let $V_1,\ldots,V_r$ be those of codimension one. Each variety is defined as the zero locus of a unique (up to a constant factor) irreducible polynomial $g_i$. To compute the multiplicity of $\NN$ by formula (\ref{e}), we need to localize $\NN$ at each principal prime ideal $\langle g_i\rangle$. Upon localization, each module $\NN_{\langle g_i\rangle}$ is defined by the same presentation matrix $B$, whose entries are now viewed as elements of the localized ring $\PP_{\langle g_i\rangle}$. Since $\PP_{\langle g_i\rangle}$ is a DVR with the unique maximal ideal $\mathfrak{m}=g_i\PP_{\langle g_i\rangle}$, one can easily reduce $B$ into its Smith normal form: 
\begin{equation}\label{snf1}
    \mathrm{SNF}(B)= (D \mid 0)\,,\qquad D=\mathrm{diag} (g_i^{s_{i1}},g_i^{s_{i2}},\ldots, g_i^{s_{iq}})\,,
\end{equation}
for some $s_{ij}\geq0$. 
This defines the splitting of $\NN_{\langle g_i\rangle}$ into the direct sum of cyclic modules $\PP_{\langle g_i\rangle}/\langle g_i^{s_{ij}}\rangle$, $j=1,\ldots, q$. According to Eqs.~(\ref{dsd}) and (\ref{eq:len_is_sum_sj}), the length of the torsion module $\NN_{\langle g_i\rangle}$ is given by the sum
\begin{equation}\label{lpp}
\ell_{\PP_{\langle g_i\rangle}}(\NN_{\langle g_i\rangle})=\sum_{j=1}^qs_{ij}\,.
\end{equation}
On the other hand, using the Smith normal form (\ref{snf1}), one finds that 
\begin{equation}\label{sij}
    \Delta_0(\NN_{\langle g_i\rangle})=c_i g_i^{\ell_i}\,,\qquad \ell_i=\sum_{j=1}^qs_{ij}
\end{equation}
for some invertible element $c_i\in \PP_{\langle g_i\rangle}$. It follows from (\ref{dp}) that $\langle \Delta_0(\NN_{\langle g_i\rangle}) \rangle = \langle \Delta_0(\NN) \rangle \otimes_\PP \PP_{\langle g_i\rangle}$, meaning that $\Delta_0(\NN)=a_i g_i^{\ell_i}$, where the polynomial $a_i \in \PP$ is not divisible by $g_i$. Localizing consequently over all prime ideals $\langle g_i\rangle$ associated with $\mathrm{supp}(\NN)$, we conclude that 
\begin{equation}\label{d0}
    \Delta_0(\NN)=c\prod_{i=1}^r g_i^{\ell_i}\,.
\end{equation}
The factor $c$ must be a nonzero constant. Indeed, any irreducible factor $p$ of $c$ does not belong to the support of $\NN$, so that $\NN_{\langle p\rangle} =0$ and $\Delta_0(\NN_{\langle p\rangle}) = 1$.
Then $\Delta_0(\NN)$ is not divisible by $p$, in contradiction with~(\ref{d0}). So, such $p$ does not exist, and $c$ is  invertible.

Now, combining Eqs.~(\ref{lpp}--\ref{d0}) and comparing with the definition (\ref{e}), we obtain 
\begin{equation*}
    \deg \Delta_0(\NN)=\sum_{i=1}^r \ell_{\PP_{\langle g_i\rangle}}(\NN_{\langle g_i\rangle})\deg g_i=e(\NN)\,.
\end{equation*}
Applying Lemma~\ref{lem:FM} completes the proof.

\section{Dimension bounds for extension modules}\label{AppC}

The following proposition (for local rings) was proved by Grothendieck as a part of the proof of his famous local duality theorem (see the implication (b)$\Rightarrow$(a) in the proof of~\cite[Th. V.3.1]{sga2}).

\begin{proposition}
Let $\PP = \mathbb{C}[p_1, \dots, p_d]$ be the polynomial ring and let $\MM$ be a finitely generated $\PP$-module. Then, 
$$\dim \ext^i_\PP (\MM, \PP ) \leq d - i$$ 
for all $i = 1, \dots, d$.
\end{proposition}

\begin{proof}
 Recall that for any prime ideal $\mathfrak{p} \in \operatorname{supp}\big(\ext^i_\PP(\MM, \PP)\big)$, the localization 
$\ext^i_\PP(\MM, \PP) \otimes_\PP \PP_\mathfrak{p} \simeq\ext^i_{\PP_\mathfrak{p}}(\MM_\mathfrak{p}, \PP_\mathfrak{p})$ is non-zero, which implies that the homological index $i$ cannot exceed the projective dimension of $\MM_\mathfrak{p}$ over the local ring $\PP_\mathfrak{p}$. Since $\PP_\mathfrak{p}$ is a regular local ring, its global dimension is equal to its Krull dimension, which matches the height of $\mathfrak{p}$. Consequently, every prime ideal in the topological support of the extension module satisfies the fundamental height inequality:
\begin{equation}\label{lb}
   i \leq \mathrm{pd}_{\PP_{\mathfrak{p}}}\MM_{\mathfrak{p}}\leq \mathrm{gl.\,dim} \PP_{\mathfrak{p}}=  \mathrm{height}\, \mathfrak{p}  \,.
\end{equation}
Since $\PP$ is a polynomial ring, the Krull dimension of the module and the heights of its supporting prime ideals are related by the standard dimension formula (which just states that the geometric dimension is the total number of variables $d$ minus the number of constraints given by the height):
$$\dim \ext^i_\PP (\MM, \PP ) = \sup \big\{ d - \operatorname{height} \mathfrak{p} \mid \mathfrak{p} \in \operatorname{supp}\big(\ext^i_\PP(\MM, \PP)\big) \big\}\,.$$ 
Substituting the lower bound (\ref{lb}) directly yields $$\dim \ext^i_\PP (\MM, \PP ) \leq d - i\,,$$ 
which completes the proof.
\end{proof}

\section{Strong integrability}\label{PrSI}

In this section, we will show that each PDE system~(\ref{Af}) is equivalent to a strongly integrable system. Then we prove Theorem~\ref{T-DoF}.

Let us start with the following auxiliary statements.

\begin{lem}\label{L-crit}
Let $B:\PP^b\langle u\rangle\to\PP^a\langle u'\rangle$ be a filtered map. 
The following conditions are equivalent:
\begin{itemize}
\item[(i)] $B$ is strict;
\item[(ii)] $\ker \mathrm{lt}(B)=\gr(\ker B)$, the filtration on $\ker B$ being induced from $\PP^b\langle u\rangle$;
\item[(iii)] the columns of $\mathrm{lt}(B)$ generate $\gr(\mathrm{im}\,B)$, where the filtration on $\mathrm{im}\,B$ is induced from $\PP^a\langle u'\rangle$.
\end{itemize}
\end{lem}

\begin{proof}
(i)$\Longleftrightarrow$(ii). The inclusion $\gr\ker B\subset\ker\mathrm{lt}(B)$ always holds. If $B$ is strict, $x\in F_s$ and $Bx\in F_{s-1}$, then $Bx=Bx'$ for some $x'\in F_{s-1}$, so that $x-x'\in\ker B\cap F_s$ has the same class as $x$ in $\gr_s$. Conversely, assume that $\ker\mathrm{lt}(B)=\gr(\ker B)$, let $y=Bx\in F_k$, and choose $x$ of minimal filtration degree $j$. If $j>k$, then the class of $x$ in $\gr_j$ belongs to $\ker\mathrm{lt}(B)=\gr\ker B$, so that $x=z+x'$ with $z\in\ker B\cap F_j$ and $x'\in F_{j-1}$; then $Bx'=y$, a contradiction.



(i)$\Longleftrightarrow$(iii).
Always $\mathrm{im}\,\gr B\subset\gr\,\mathrm{im}B$, and $\mathrm{im}\,\gr B$ is generated by the columns of $\mathrm{lt}(B)$. If $B$ is strict, these modules are equal. 
Conversely, if equality holds and $y\in\mathrm{im}B\cap F_s$, then $[y]_s=\gr B(\xi)$ for some $\xi\in\gr_s$. Lifting $\xi$ to $x\in F_s$ gives $y-Bx\in\mathrm{im}B\cap F_{s-1}$, and induction on $s$ yields $y\in B(F_s)$.
\end{proof}


\begin{lem}\label{L-strict}
\textup{(a)} Let $A:\PP^n\langle-\theta\rangle\to\PP^m\langle-\kappa\rangle$ be a strict map of filtered modules and $D\in\PP^{l\times m}$. Give the rows of $DA$ any weights $\kappa'$ for which the map $B:=\binom{A}{DA}:\PP^n\langle-\theta\rangle\to\PP^{m+l}\langle-\kappa,-\kappa'\rangle$ is filtered. Then $B$ is strict.

\textup{(b)} Dually, let $A^T:\PP^m\langle\kappa\rangle\to\PP^n\langle\theta\rangle$ be strict and $C\in\PP^{n\times k}$. Give the columns of $AC$ any weights $\theta'$ for which $(A\,|\,AC)$ is filtered. Then $(A\,|\,AC)^T$ is strict.
\end{lem}
\begin{proof}
(a) Let $y$ be an arbitrary element of $\mathrm{im} B$ with {$|y|\le s$}; we need to prove that this element has a pre-image of degree at most $s$. Let $y=Bx$. The first $m$ components of $y$ form $Ax$. Since 
$|Ax|\le |y| \le s$
and the map $A$ is strict, 
there exists another $x' \in {\PP^n\langle-\theta\rangle}$ with {$|x'|\le |Ax|\le s$} such that $Ax'=Ax$. Then $Bx'=(Ax';DAx')=y$.

The part (b) is (a) applied to $A^T$, because $(A\,|\,AC)^T=\binom{A^T}{C^TA^T}$ with the dual weights.
\end{proof}

The following theorem was conjectured in \cite[Conj.~4.15]{LP}.
\begin{theorem}\label{T-split}
Let $A\in\PP^{m\times n}$ with  weights $(\theta,\kappa)$. There exist matrices $C\in\PP^{n\times k}$, $D\in\PP^{l\times m}$ and weights $\theta'\in\mathbb Z^k$, $\kappa'\in\mathbb Z^l$ such that
\begin{equation}\label{Bsplit}
B=\binom{1_m}{D}\,A\,\big(1_n\,|\,C\big)=\begin{pmatrix}A&AC\\ DA&DAC\end{pmatrix}
\end{equation}
is strongly integrable with respect to $\big((\theta,\theta'),(\kappa,\kappa')\big)$. Moreover,
\begin{equation}\label{cokerB}
\coker B^T\simeq\coker A^T\oplus\PP^k\,,\qquad \coker B\simeq\coker A\oplus\PP^l\, ,
\end{equation}
so that $\tor(\coker B^T)\simeq\tor(\coker A^T)$. 
\end{theorem}
\begin{proof}
Recall that elements  $g_1,\dots, g_r$ of a submodule $\NN\subset\PP^a\langle u'\rangle$ form a \emph{Macaulay basis} ($H$-basis or standard basis with respect to the filtration \cite{Macaulay,Sauer2001}) of $\NN$ if $\mathrm{lt}(g_1),\dots,\mathrm{lt}(g_r)$ generate $\gr\NN$. A Macaulay basis always exists:  pick elements whose leading forms generate the finitely generated module $\gr\NN$. By Lemma \ref{L-crit}, a filtered map defined by the matrix  $A$ is strict if the columns of the matrix form a Macaulay basis of its image and the weighted degree $|Ae_j|$ of {the} $j$-th column $Ae_j \in \PP^m\langle u'\rangle$ equals $u_j$, the weight of the $j$-th basis vector of the source. 

First, we extend the columns of $A$ to a Macaulay basis of the module they generate (that is, we complete the adjoint system by its hidden 
differential consequences). By the above, such a basis always exists.  This means that we choose $c_1,\dots,c_k\in\mathrm{im}A$ such that the columns of $\mathrm{lt}(A)$ together with $\mathrm{lt}(c_1),\dots,\mathrm{lt}(c_k)$ generate $\gr(\mathrm{im}A)\subset\gr\PP^m\langle-\kappa\rangle$. Write $c_j=Aq_j$, put $C=(q_1,\dots,q_k)$ and $\theta'_j:={-|c_j|}$, the exact weight. Then $A':=(A\,|\,AC)$ is of degree zero, $\mathrm{im}A'=\mathrm{im}A$, and $A'$ is strict by Lemma~\ref{L-crit}.

Next, we extend the rows of $A'$ to a Macaulay basis of the module they generate, i.e., we complete the system itself. Namely, we choose $r_b=A'^Td_b\in\mathrm{im}A'^T$, $b=1,\dots,l$, such that the columns of $\mathrm{lt}(A'^T)$ and $\mathrm{lt}(r_1),\dots,\mathrm{lt}(r_l)$ generate $\gr(\mathrm{im}A'^T)$. Put $\kappa'_b:=|r_b|$ and let $D$ have rows $d_b^T$. Then $B:=\binom{A'}{DA'}$ coincides with (\ref{Bsplit}). Its transpose $B^T=(A'^T\,|\,A'^TD^T)$ is strict by Lemma~\ref{L-crit}, and $B$ is strict by Lemma~\ref{L-strict}(a), because $A'$ is strict.

Now, we have $B^T=\binom{1_n}{C^T}A^T(1_m\,|\,D^T)$, and $(1_m\,|\,D^T)$ is surjective, so $\mathrm{im}B^T=\iota(\mathrm{im}A^T)$ with $\iota(x)=(x,C^Tx)$. Since $\PP^{n+k}=\iota(\PP^n)\oplus(0\oplus\PP^k)$, we get $\coker B^T\simeq\coker A^T\oplus\PP^k$. The second isomorphism is proved in the same way, and the rest follows from the cokernel isomorphisms. 
\end{proof}

The extended PDE system defined by the  matrix symbol (\ref{Bsplit}) reads 
\begin{equation*}
   \hat A(f+\hat C\psi)=0\,, \qquad \hat D\hat A(f+\hat C\psi)=0 \,,
\end{equation*}
where $k$ new fields $\psi$ are known as \emph{Stückelberg fields} \cite{Stueckelberg, BDGT, SLL}. They are pure gauge, with new gauge symmetries $\delta f=-\hat C\varepsilon$, $\delta\psi=\varepsilon$, which account for the free summand $\PP^k$ in (\ref{cokerB}). The $l$ new equations are differential consequences, i.e.,  hidden integrability conditions made explicit, with new Noether identities $(-\hat D\,|\,1)\hat B=0$.

\subsection*{Proof of Theorem~\ref{T-DoF}}

The idea of the proof is to connect the matrix $A$ with its leading matrix $\mathrm{lt}(A)$ by a one-parameter family of \emph{homogeneous} matrices and to apply the homogeneous formula (\ref{N1}) to the whole family. This is done using a standard commutative algebra tool called the {\em Rees ring}.

Let $R=\PP[t]$ be the polynomial ring in $d+1$ variables graded by $\deg p_\mu=\deg t=1$, and let $R^k\langle u\rangle=\bigoplus_j R(-u_j)$ be a graded free $R$-module. Setting $t=1$ identifies the homogeneous component $R^k\langle u\rangle_s$ with $F_s\PP^k\langle u\rangle$; under this identification, the multiplication by $t$ becomes the inclusion $F_s\subset F_{s+1}$. In the same way, $R$ is identified with the Rees ring $\bigoplus_k (F_k\PP)\,t^k\subset\PP[t]$. For a filtered map $B:\PP^b\langle u\rangle\to\PP^a\langle u'\rangle$, let $B^h: R^b\langle u\rangle\to R^a\langle u'\rangle$ be the homogeneous map of degree zero with the entries
$$
B^h_{ij}=t^{\,u_j-u'_i}\,B_{ij}(p_1/t,\ldots,p_d/t)\,.
$$
Then $B^h|_{t=1}=B$, $B^h|_{t=0}=\mathrm{lt}\, B$, and $(B^h)^T=(B^T)^h$ for the dual weights. In particular,
$$
\coker B^h/(t-1)\coker B^h\simeq\coker B\,,\qquad \coker B^h/t\,\coker B^h\simeq\coker(\mathrm{lt}\,B )\,.
$$

\begin{lem}\label{L-hom}
A filtered map $B$ is strict if and only if $t$ is a non-zero-divisor on $\coker B^h$. In this case, $(\coker B^h)_s=F_s(\coker B)$ for all $s$, where the filtration on $\coker B$ is induced from $\PP^a\langle u'\rangle$; that is, $\coker B^h$ is the Rees module $\bigoplus_s F_s(\coker B)\,t^s$ of $\coker B$.
\end{lem}
\begin{proof}
Denote for simplicity the source and the target of $B$ by $S = \PP^b\langle u\rangle$ and $T = \PP^a\langle u'\rangle$.
By the above identification, $(\coker B^h)_s=F_s S/B(F_s T)$, and the multiplication by $t$ is the natural map $F_s T/B(F_s S)\to F_{s+1} T/B(F_{s+1} S)$. It is injective for all $s$ if and only if $B(F_{s+1} S)\cap F_s T=B(F_s S)$ for all $s$. Since $\mathrm{im}\,B=\bigcup_{k}B(F_{s+k} S)$, the latter is equivalent to $\mathrm{im}\,B\cap F_s T=B(F_s S)$ for all $s$, i.e., to the strictness of $B$. If $B$ is strict, then $(\coker B^h)_s=F_s T/(\mathrm{im}\,B\cap F_s S)=F_s T/F_s (\mathrm{im}\,B\cap S)=F_s(\coker B)$.
\end{proof}

\begin{lem}\label{L-spec}
Let $X$ be a finitely generated graded $R$-module such that $t$ is a non-zero-divisor on $X$, and let $\Phi$ be a graded free resolution of $X$. Then $\Phi/t\Phi$ is a graded free resolution of the $\PP$-module $X/tX$ with the same Betti numbers.
\end{lem}
\begin{proof}
The homology of the complex $\Phi/t\Phi=\Phi\otimes_RR/tR$ is $\mathrm{Tor}^R_k(X,R/tR)$. Computing it via the graded free resolution $0\to R(-1)\xrightarrow{\,t\,}R$ of the $R$-module $R/tR$, we see that 
these Tor modules are the homologies of the complex $0\to X(-1)\xrightarrow{\,t\,}X$.
So, the module $\mathrm{Tor}^R_k(X,R/tR)$ vanishes for $k\ge 2$, is equal to $(0:_Xt)(-1)=0$ for $k=1$, and to $X/tX$ for $k=0$. 
\end{proof}

\begin{proof}[Proof of Theorem~\ref{T-DoF}]
Consider the homogeneous matrix $\tilde A=A^h:R^n\langle-\theta\rangle\to R^m\langle-\kappa\rangle$ and its transpose $\tilde A^T=(A^T)^h:R^m\langle\kappa\rangle\to R^n\langle\theta\rangle$. One can regard $\tilde A$ as the symbol of a homogeneous PDE system in $d+1$ dimensions, so that all the results of Section~\ref{HS} apply to it, with $\PP$ replaced by $R$ and $d$ by $d+1$. Let $\widetilde{\mathbf G}$ be a graded two-sided resolution of $\tilde A^T$ over $R$, obtained by splicing a graded free resolution $\Phi'$ of $\coker\tilde A^T$ with the dual of a graded free resolution $\Phi$ of $\coker\tilde A$, and let $\tilde\beta_{ji}$ be its Betti numbers. By (\ref{N1}) and (\ref{t=k/i}),
\begin{equation}\label{hom-R}
\sum_{i,j}(-1)^i\,j\,\tilde\beta_{ji}=e\big(\tor_R(\coker\tilde A^T),\,d\big)\,,
\end{equation}
where $e(X,d)$ denotes the coefficient of $(1-z)^{-d}$ in the Laurent expansion at $z=1$ of the Hilbert series of a graded $R$-module $X$ with $\dim X\le d$.

Let $\MM=\coker A^T$ be equipped with the filtration induced from $\PP^n\langle\theta\rangle$, and let $\NN=\tor(\MM)$ with $F_s\NN=\NN\cap F_s\MM$. Since $A^T$ is strict, $\coker\tilde A^T=\bigoplus_sF_s\MM\,t^s\subset\MM[t]$ by Lemma~\ref{L-hom}. An element of $\MM[t]$ is annihilated by a nonzero element of $R$ if and only if all its coefficients belong to $\NN$, that is, the torsion submodule of the $\PP[t]$-module $\MM[t]$ is $\NN[t]$. Hence, $\tor_R(\coker\tilde A^T)=\bigoplus_sF_s\NN\,t^s$, and the Hilbert series of this module is $\sum_s\dim_{\mathbb C}(F_s\NN)\,z^s=H_\NN(z)/(1-z)$. Therefore, the right-hand side of (\ref{hom-R}) is equal to $e(\NN,d-1)=e(\NN)$.

Since both $A$ and $A^T$ are strict, $t$ is a non-zero-divisor on $\coker\tilde A$ and on $\coker\tilde A^T$ by Lemma~\ref{L-hom}. By Lemma~\ref{L-spec}, the complexes $\Phi/t\Phi$ and $\Phi'/t\Phi'$ are graded free resolutions of $\coker(\mathrm{lt}\, A)$ and $\coker(\mathrm{lt}\,A)^T$, respectively. Thus, $\widetilde{\mathbf G}/t\,\widetilde{\mathbf G}$ is a graded two-sided resolution of $(\mathrm{lt}\,A)^T$ over $\PP$ with the same Betti numbers $\tilde\beta_{ji}$.

Finally, by (\ref{N1}), the sum $\sum_{i,j}(-1)^ij\beta_{ji}$ is the same for all graded two-sided resolutions of $(\mathrm{lt}\,A)^T$: it is equal to the multiplicity of the module $\ext^1_\PP(\coker(\mathrm{lt}\,A),\PP)$. Applying this to the resolutions $\mathbf G$ and $\widetilde{\mathbf G}/t\,\widetilde{\mathbf G}$ and using (\ref{hom-R}), we obtain
\[
\sum_{i,j}(-1)^i\,j\,\beta_{ji}=\sum_{i,j}(-1)^i\,j\,\tilde\beta_{ji}=e(\NN)\,.\qedhere
\]
\end{proof}


\begin{thebibliography}{99}

\bibitem{Dirac}
P.A.M. Dirac, “Lectures on Quantum Mechanics”, Belfer Graduate School of Science, Yeshiva University, (1964) -
Quantum theory - 87 pages.


\bibitem{HT}
Henneaux M and Teitelboim C 1992
\emph{Quantization of Gauge Systems}
(Princeton, NJ: Princeton University Press)



\bibitem{Einstein1956}
Einstein A 1956
Appendix II: Relativistic theory of the non-symmetric field
in \emph{The Meaning of Relativity}, 5th edn
(Princeton, NJ: Princeton University Press), pp 326--360

\bibitem{Mariwalla1974}
Mariwalla K H 1974
Applications of the concept of strength of a system of partial
differential equations
\emph{J. Math. Phys.} 15 468--473
(doi: 10.1063/1.1666669)

\bibitem{Schutz1975}
Schutz B F 1975
On the strength of a system of partial differential equations
\emph{J. Math. Phys.} 16 855--856
(doi: 10.1063/1.522619)

\bibitem{Matthews1987}
Matthews N F J 1987
On the strength of Maxwell's equations
\emph{J. Math. Phys.} 28 810--814

\bibitem{Sue1991}
Su\'e M 1991
Involutive systems of differential equations:
Einstein's strength versus Cartan's degr\'e d'arbitraire
\emph{J. Math. Phys.} 32 392--399

\bibitem{Seiler1994}
Seiler W M 1994
On the arbitrariness of the general solution of an involutive
partial differential equation
\emph{J. Math. Phys.} 35 486--498
(doi: 10.1063/1.530739)


\bibitem{GR}
Garecki, Janusz, and Rainer Schimming. ``A possible theoretical test for quadratic gravity in $d>4$ dimensions.''
Reports on Mathematical Physics 51.2-3 (2003): 197-203. 


\bibitem{Seiler}
Seiler W M 2010
\emph{Involution: The Formal Theory of Differential Equations
and Its Applications in Computer Algebra}
(Algorithms and Computation in Mathematics vol 24)
(Berlin: Springer)



\bibitem{KLS1}
Kaparulin D S, Lyakhovich S L and Sharapov A A 2013
Consistent interactions and involution
\emph{J. High Energy Phys.} 2013(01) 035
(doi: 10.1007/JHEP01(2013)035)




\bibitem{Oberst1990}
Oberst U 1990 Multidimensional constant linear systems {\it Acta Appl. Math.} {\bf 20} 1--175.



\bibitem{Zerz2000}

Zerz E 2000 \textit{Topics in Multidimensional Linear Systems Theory} (\textit{Lecture Notes in Control and Information Sciences} vol 256) (London: Springer)

\bibitem{Zerz2003}
Zerz E 2003 Autonomy, controllability, and extension modules \textit{PAMM} \textbf{2} 452--455. 




\bibitem{Fabia}
A.~Fabia\'nska and A.~Quadrat,
{``{Applications of the
  Quillen-Suslin theorem to multidimensional systems theory},''} in {\em
  {Gr\"obner Bases in Control Theory and Signal Processing}}, H.~A. Park and
  G.~Regensburger, eds., pp.~23--106.
\newblock De Gruyter, Berlin, Boston, 2007.



\bibitem{Robertz2015}
Robertz, D.: Recent progress in an algebraic analysis approach to linear systems. Multidim. Syst. Sign. Process. \textbf{26}, 349--388 (2015). 



\bibitem{LP}
Lyakhovich S and Piontkovski D 2025
Degree of freedom count in linear gauge invariant PDE systems
arXiv:2501.16042 [math-ph]

\bibitem{Eh}
Ehrenpreis L 1970
\emph{Fourier Analysis in Several Complex Variables}
(Pure and Applied Mathematics vol 17)
(New York: Wiley-Interscience)

\bibitem{Pal}
Palamodov V P 1970
\emph{Linear Differential Operators with Constant Coefficients}
(Die Grundlehren der mathematischen Wissenschaften vol 168)
(Berlin: Springer-Verlag)

\bibitem{JEB}
Bj\"ork J-E 1979
\emph{Rings of Differential Operators}
(North-Holland Mathematical Library vol 21)
(Amsterdam: North-Holland)

\bibitem{Malgr}
Malgrange B 1964
Syst\`emes diff\'erentiels \`a coefficients constants
\emph{S\'eminaire Bourbaki} vol 8, exp. 246, pp 79--89
(Paris: Soci\'et\'e Math\'ematique de France)



\bibitem{AN}
Andreotti A and Nacinovich M 1976
Complexes of partial differential operators
\emph{Ann. Scuola Norm. Sup. Pisa Cl. Sci.} (4) 3 553--621



\bibitem{Eisenbud}
Eisenbud D 1995
\emph{Commutative Algebra with a View Toward Algebraic Geometry}
(Graduate Texts in Mathematics vol 150)
(New York: Springer)


\bibitem{Bourbaki}
Bourbaki N 1998
\emph{Commutative Algebra: Chapters 1--7}
(Elements of Mathematics)
(Berlin: Springer)

\bibitem{KLS}
Kaparulin D S, Lyakhovich S L and Sharapov A A 2011
Local BRST cohomology in (non-)Lagrangian field theory
\emph{J. High Energy Phys.} 2011(09) 006
(doi: 10.1007/JHEP09(2011)006)

\bibitem{AB}
Auslander M and Bridger M 1969
\emph{Stable Module Theory}
\emph{Mem. Am. Math. Soc.} 94, 146 pp
(doi: 10.1090/memo/0094)

\bibitem{Kolchin}
Kolchin E R 1973
\emph{Differential Algebra and Algebraic Groups}
(New York: Academic Press)

\bibitem{MP1980}
Mikhalev A V and Pankrat'ev E V 1980
Differential dimension polynomial of a system of differential equations
\emph{Algebra} (collection of papers)
(Moscow: Moscow State University Press) pp~57--67 (in Russian)

\bibitem{KLMP}
Kondratieva M V, Levin A B, Mikhalev A V and Pankratiev E V 1999
\emph{Differential and Difference Dimension Polynomials}
(Mathematics and Its Applications vol. 461)
(Dordrecht: Kluwer Academic Publishers)

\bibitem{Blan}
Blanchfield R C 1957
Intersection theory of manifolds with operators with applications to knot theory
\emph{Ann. Math.} 65 340--356

\bibitem{Stelle}
Stelle K S 1977
Renormalization of higher-derivative quantum gravity
\emph{Phys. Rev. D} 16 953--969
(doi: 10.1103/PhysRevD.16.953)

\bibitem{BL1987}
Buchbinder I L and Lyakhovich S L 1987
Canonical quantisation and local measure of $R^2$ gravity
\emph{Class. Quantum Grav.} 4 1487--1501

\bibitem{sga2}
Grothendieck A and Raynaud M 2005
\emph{Cohomologie locale des faisceaux coh\'erents et th\'eor\`emes
de Lefschetz locaux et globaux (SGA 2)}
(New edition prepared by Y Laszlo)
arXiv:math/0511279 [math.AG]







\bibitem{Macaulay}
Macaulay F S 1916
\emph{The Algebraic Theory of Modular Systems}
(Cambridge Tracts in Mathematics and Mathematical Physics vol 19)
(Cambridge: Cambridge University Press)




\bibitem{Sauer2001}
Sauer T 2001
Gr\"obner bases, H-bases and interpolation
\emph{Trans. Am. Math. Soc.} 353 2293--2308


\bibitem{RossiSharifan2009}
Rossi M E and Sharifan L 2009
Minimal free resolution of a finitely generated module over a regular local ring
\emph{J. Algebra} 322 3693--3712



\bibitem{Stueckelberg}
Ruegg H and Ruiz-Altaba M 2004
The Stueckelberg field
\emph{Int. J. Mod. Phys. A} 19 3265--3348

\bibitem{BDGT}
Boulanger, N., Deffayet, C., Garcia-Saenz, S., \& Traina, L. (2018). Consistent deformations of free massive field theories in the Stueckelberg formulation. Journal of High Energy Physics, 2018(7), 1-34.


\bibitem{SLL}
Lyakhovich, S. L. (2021). General method for including Stueckelberg fields. The European Physical Journal C, 81(5), 472.




\end{thebibliography}
\end{document}